\documentclass[10pt,a4paper]{article}
\usepackage[utf8]{inputenc}
\usepackage[T1]{fontenc}
\usepackage{lmodern}
\usepackage[a4paper,margin=2.5cm]{geometry}
\usepackage{amsmath,amssymb,amsfonts,amsthm}
\usepackage{dsfont}
\usepackage{microtype}
\usepackage{graphicx}
\usepackage{booktabs}
\usepackage{authblk}
\usepackage{xcolor}
\usepackage{tikz}
\usetikzlibrary{arrows}
\IfFileExists{DejaVuSans.sty}{\usepackage[scaled=0.92]{DejaVuSans}}{}
\definecolor{plotGreen}{HTML}{9FCF69}
\definecolor{plotBlue}{HTML}{33ACDC}

\usepackage[backend=biber,style=ieee,isbn=false,sortcites,maxbibnames=6,minbibnames=1,safeinputenc]{biblatex}
\usepackage{xurl}
\usepackage[colorlinks=true,linkcolor=blue,citecolor=blue,urlcolor=blue]{hyperref}
\hypersetup{
    bookmarksdepth=3,
    pdftitle={On the Min-Entropy Asymptotics of Binary Context Graphs},
    pdfauthor={Javier Blanco-Romero and Florina Almenares Mendoza}
}
\newtheorem{theorem}{Theorem}
\newtheorem{lemma}[theorem]{Lemma}
\newtheorem{corollary}[theorem]{Corollary}
\newtheorem{proposition}[theorem]{Proposition}
\newtheorem{conjecture}[theorem]{Conjecture}
\theoremstyle{definition}
\newtheorem{definition}[theorem]{Definition}
\newtheorem{example}[theorem]{Example}

\title{\textbf{On the Min-Entropy Asymptotics\\of Binary Context Graphs}}
\author{Javier Blanco-Romero\thanks{Corresponding author:
    \href{mailto:frblanco@pa.uc3m.es}{\texttt{frblanco@pa.uc3m.es}}}}
\author{Florina Almenares Mendoza}
\affil{Department of Telematic Engineering, Universidad Carlos III de Madrid, Legan\'es, Madrid, 28911, Spain}

\date{}

\begin{document}
\maketitle

\begin{abstract}
A binary source chooses at each step between a fair coin and a set of parity rules. Its min-entropy rate
attains the noise floor exactly when some sequence satisfies every rule at every step. We test compatibility
using the greatest common divisor of the rule polynomials over the binary field. For incompatible rules,
polynomial identities bound the frequency of violations. This gives finite-block min-entropy bounds and the
exact rate for generalized binary autoregressive (gbAR) sources with two active lags. For equal negative
coefficients, we determine the rate through order five and conjecture that a periodic word with two equal runs
is optimal at every order. Within this family, the optimal ratio of run length to
memory converges to a unique limit.
\end{abstract}


\section{Introduction}
\label{sec:introduction}

Suppose a binary source flips the previous bit with probability $0.35$, flips the bit two steps back with
probability $0.25$, and otherwise tosses a fair coin. After $01$, the most likely next bit is $0$, with
probability $0.55$. Choosing the more likely bit at each step gives the alternating guess $01$, with
probability $0.55^2$. Guessing $1$ first has probability $0.45$ and leaves the context $11$, from which $0$
has probability $0.80$. The two-bit guess $10$ is therefore more likely, since $0.45\cdot0.80>0.55^2$.

The negative logarithm of the largest block probability is the block min-entropy~\cite{renyi1961measures}. A
predictor who observes the starting context can choose a different guess for each
context~\cite{dodis2008fuzzy,kelsey2015predictive,blanco2025machine}. We compare predictors who start in the
most favorable context, observe a context drawn from the stationary law, or guess without seeing the context.
For stationary sources of finite memory, the three min-entropies differ by a bounded number
of bits, independent of block length.

Kamath and Verd\'u~\cite[Theorem~2]{kamath2016estimation} express the min-entropy rate of a finite irreducible
aperiodic Markov chain as the minimum mean cost of a directed cycle. In a binary source of memory $p$, the
vertices are the $p$-bit contexts and each edge costs the negative logarithm of its transition probability.
The same cycle formula gives the rate in all three guessing problems. Since the graph can have $2^p$ states,
we ask when the rate can be computed directly from the rules that generate the bits.

In the generalized binary autoregressive (gbAR) model of Jentsch and Reichmann~\cite{jentsch2019generalized},
the source copies or flips a bit at a randomly selected lag, or draws a fresh noise bit. With uniform noise of
weight $\beta$, each transition probability is at most $1-\beta/2$. To attain this bound at every step, a
sequence must satisfy all active rules. In the opening example, flipping the previous bit at every step forces
bits two steps apart to agree. The second rule requires them to differ.

For mixtures of parity rules, including gbAR, a polynomial gcd over $\mathbb F_2$ and evaluations at $1$
decide whether the rules are compatible. If they conflict, a polynomial identity forces at least one violation
in every window of a fixed length. Counting violations gives a lower bound on block min-entropy. For two
active lags we construct periodic words that attain the resulting rate bound for all weights and signs.

With more lags, the cost can depend on how often several rules fail at the same step. Consider equal negative
coefficients at lags $1$ through $p$. As their total magnitude tends to zero, the leading term in the entropy
deficit depends only on the number of equal-bit pairs at distances $1$ through $p$, a counting problem studied
by D\k{e}bski, Lonc and Rz\k{a}\.zewski~\cite{debski2017sequences}. At order five the mean disagreement count
alone gives a strict lower bound on the rate. We obtain the exact rate by also bounding the expected number
of disagreements in excess of three.

\section{Min-entropy of finite-memory binary sources}
\label{sec:finite_state}

Throughout, $\log$ denotes $\log_2$, $\ln$ is the natural logarithm, and $\oplus$ denotes addition modulo two
(XOR). Fix a stationary binary source $X=(X_t)_{t\in\mathbb Z}$ whose conditional distribution of $X_t$ given
the entire past depends only on the $p$ preceding bits, where $p\ge1$ is an integer.

Just before time $t$ the context is $U_t=(X_{t-p},\ldots,X_{t-1})\in\mathcal C_p=\{0,1\}^p$. We list bits
oldest first, so lag $i$ in $u=(u_1,\ldots,u_p)$ corresponds to $u_{p+1-i}$. Write $\pi(u)=P(U_t=u)$ and
restrict all context sums and maxima to the stationary support $\mathcal S_p=\{u:\pi(u)>0\}$. From context $u$
the source emits $x\in\{0,1\}$ with probability $P(x\mid u)=P(X_t=x\mid U_t=u)$ and moves to
\[
    T(u,x)=(u_2,\ldots,u_p,x),\qquad U_{t+1}=T(U_t,X_t).
\]

\subsection{Generalized binary autoregressive sources}
\label{subsec:gbar_definition}

The gbAR model extends discrete autoregressive mixtures by allowing a selected bit to be
complemented~\cite{jacobs1978discrete,jentsch2019generalized}.

\begin{definition}[gbAR source]
\label{def:gbar}
Let $\alpha_1,\ldots,\alpha_p\in(-1,1)$ and $\beta\in(0,1]$ satisfy $\sum_{i=1}^p|\alpha_i|+\beta=1$, and let
$\epsilon\in[0,1]$. A gbAR($p$) source is a stationary binary order-$p$ Markov chain generated as follows. At
each time $t$, independently of the past, a selector chooses lag $i$ with probability $|\alpha_i|$, or noise
with probability $\beta$. If lag $i$ is chosen, then $X_t=X_{t-i}$ when $\alpha_i>0$ and $X_t=X_{t-i}\oplus1$
when $\alpha_i<0$. If noise is chosen, $X_t$ is an independent Bernoulli($\epsilon$) bit. The source
has uniform noise when $\epsilon=1/2$.
\end{definition}

Unless stated otherwise, we take $\epsilon=1/2$. An output receives half the noise weight and
the weight of each rule it satisfies,
\begin{equation}
\label{eq:gbar_transition}
P(x_t\mid x_{t-p},\ldots,x_{t-1})
=\frac{\beta}{2}
+\sum_{i:\alpha_i>0}|\alpha_i|\mathds{1}_{\{x_t=x_{t-i}\}}
+\sum_{i:\alpha_i<0}|\alpha_i|\mathds{1}_{\{x_t\ne x_{t-i}\}},
\end{equation}
where $\mathds{1}_{E}$ equals $1$ when event $E$ holds and $0$ otherwise. Every transition
probability lies in $[\beta/2,1-\beta/2]$.

\begin{proposition}[Ergodicity of uniform-noise gbAR]
\label{prop:gbar_ergodicity}
Every uniform-noise gbAR($p$) context chain is irreducible and aperiodic, with a unique stationary
distribution of full support $\mathcal S_p=\mathcal C_p$.
\end{proposition}

\begin{proof}
From any context, emitting the $p$ bits of any target context has probability at least $(\beta/2)^p>0$, so the
$p$th power of the transition matrix is strictly positive.
\end{proof}

\subsection{Conditional and unconditional block min-entropy}

A finite-valued random variable $Z$ has min-entropy
\[
    H_\infty(Z)=-\log\max_zP(Z=z).
\]
For $n\ge1$, write $X_t^{t+n-1}=(X_t,\ldots,X_{t+n-1})$ for an output block of length $n$ and
$x_1^n\in\{0,1\}^n$ for a realization. The worst-context and average-conditional min-entropies per symbol are
\begin{align}
    h_\infty^{\mathrm{worst}}(n)
    &:=-\frac1n\log\max_{\substack{u\in\mathcal S_p\\x_1^n\in\{0,1\}^n}}
       P(X_t^{t+n-1}=x_1^n\mid U_t=u),
    \label{eq:worst_rate}\\
    \widetilde h_\infty^{\mathrm{avg}}(n)
    &:=-\frac1n\log\sum_{u\in\mathcal S_p}\pi(u)
       \max_{x_1^n}P(X_t^{t+n-1}=x_1^n\mid U_t=u).
    \label{eq:avg_rate}
\end{align}
These quantities are related to the unconditional block min-entropy rate by
\begin{equation}
\label{eq:block_sandwich}
    h_\infty^{\mathrm{worst}}(n)
    \le \widetilde h_\infty^{\mathrm{avg}}(n)
    \le \frac1nH_\infty(X_t^{t+n-1})
    \le h_\infty^{\mathrm{worst}}(n)+\frac{\Delta_0}{n},
\end{equation}
where $\Delta_0=-\log\min_{u\in\mathcal S_p}\pi(u)$. The maximum conditional guessing probability is at least
its stationary average. This average is at least the success probability of any fixed guess that ignores the
context~\cite{blanco2025machine}. For the last inequality, take a maximizing pair $(u,x_1^n)$ in
\eqref{eq:worst_rate}. The unconditional probability of $x_1^n$ is at least $\pi(u)$ times its conditional
probability given $u$, and $\pi(u)\ge2^{-\Delta_0}$.

If one of the three rates converges, all three have the same limit $h_\infty$. Write $H_*(n)$ for any of the
unnormalized entropies $n h_\infty^{\mathrm{worst}}(n)$, $n\widetilde h_\infty^{\mathrm{avg}}(n)$,
and $H_\infty(X_1^n)$.

\begin{definition}[SIMTP chain~\cite{blanco2025machine}]
\label{def:simtp}
An order-$p$ chain has \emph{state-independent maximum transition probability} (SIMTP) if there is a constant
$P_{\max}$ such that $g_1(u):=\max_xP(x\mid u)=P_{\max}$ for every $u\in\mathcal S_p$.
\end{definition}

In a SIMTP chain, every context admits a transition of probability $P_{\max}$. A greedy continuation therefore
attains the upper bound $P_{\max}^n$ on the probability of a length-$n$ path. For every $n\ge1$,
\begin{equation}
\label{eq:simtp_benchmark}
    h_\infty^{\mathrm{worst}}(n)
    =\widetilde h_\infty^{\mathrm{avg}}(n)
    =-\log P_{\max},
    \qquad
    h_\infty=-\log P_{\max}.
\end{equation}
The argument in~\cite{blanco2025machine} for the average-conditional identity and rate covers the
worst-context identity as well, while the unconditional entropy $H_\infty(X_1^n)$ may
retain a bounded initial-state offset.

\subsection{Minimum mean cycles and potentials}

The context graph has vertex set $\mathcal S_p$ and one directed edge $u\xrightarrow{x}T(u,x)$ for every
transition with $P(x\mid u)>0$, weighted by the nonnegative cost
\begin{equation}
\label{eq:edge_cost}
    c(u,x)=-\log P(X_t=x\mid U_t=u).
\end{equation}
A directed cycle $C=(u_0\xrightarrow{x_0}u_1,\ldots, u_{\ell-1}\xrightarrow{x_{\ell-1}}u_0)$ has mean cost
\[
    \mu(C)=\frac1\ell\sum_{j=0}^{\ell-1}c(u_j,x_j).
\]
Every closed walk decomposes into simple cycles. Its mean cost is the length-weighted average of their mean
costs. The following version of the cycle formula~\cite{kamath2016estimation} also covers reducible and
periodic chains on the stationary support.

\begin{theorem}[Minimum mean cycle formula]
\label{thm:cycle_formula}
On the stationary support of a finite-memory binary source,
\[
    h_\infty=\mu^*:=\min_C\mu(C).
\]
A simple cycle of length at most $|\mathcal S_p|\le2^p$ attains the minimum.
\end{theorem}

\begin{proof}
The cost of a path is the negative logarithm of its conditional probability. Every vertex has an outgoing
edge, so the finite graph contains a cycle. By cycle decomposition, some simple cycle $C$ attains $\mu^*$.
Following $C$ for $n$ steps costs $n\mu^*+O(1)$, since only the final traversal may be incomplete. Thus
$\limsup_n h_\infty^{\mathrm{worst}}(n)\le\mu^*$.

Conversely, remove closed subwalks from any length-$n$ path until the remaining path is simple. Each removed
subwalk has mean cost at least $\mu^*$. The remaining path has at most $|\mathcal S_p|-1$ edges, all of
nonnegative cost. The original cost is therefore at least $\mu^*(n-|\mathcal S_p|+1)$. Dividing by $n$ gives
the lower bound on the limit inferior. Equation~\eqref{eq:block_sandwich} gives the
same limit for the other two rates.
\end{proof}

Any cycle gives an upper bound on $h_\infty$. To certify a lower bound, assign a potential $\varphi(u)$ to
each vertex. Adding $\varphi(u)-\varphi(v)$ to the cost of each edge $u\to v$
leaves every cycle cost unchanged.

\begin{lemma}[Lower bounds from vertex potentials]
\label{lem:potential_certificate}
Under the assumptions of Theorem~\ref{thm:cycle_formula}, suppose a function
$\varphi:\mathcal S_p\to\mathbb R$ and a real number $\lambda$ satisfy
\begin{equation}
\label{eq:dual_certificate}
    c(u,x)+\varphi(u)-\varphi(T(u,x))\ge\lambda
\end{equation}
for every edge. Then $h_\infty\ge\lambda$, with equality whenever the tight edges (those where
\eqref{eq:dual_certificate} is an equality) contain a directed cycle. Conversely, some potential $\varphi$
satisfies \eqref{eq:dual_certificate} with $\lambda=\mu^*$.
\end{lemma}

\begin{proof}
Summing \eqref{eq:dual_certificate} around a cycle $C$ cancels the potential differences and gives
$\mu(C)\ge\lambda$. Thus $h_\infty\ge\lambda$, with equality if some cycle consists entirely of tight edges.

Conversely, subtract $\mu^*$ from every edge cost so that no directed cycle has negative total weight. Add an
auxiliary vertex with a zero-cost edge to every $u\in\mathcal S_p$, and let $\varphi(v)$ be the shortest-path
distance from that vertex to $v$, which is finite because no negative cycle exists. Every edge
$u\xrightarrow{x}v$ then obeys the shortest-path inequality
\[
    \varphi(v)\le\varphi(u)+c(u,x)-\mu^*
    \quad\Longleftrightarrow\quad
    c(u,x)+\varphi(u)-\varphi(v)\ge\mu^*.\qedhere
\]
\end{proof}

Karp's algorithm computes $\mu^*$ in $O(NM)$ operations on a strongly connected graph with $N$ vertices and
$M$ edges~\cite{karp1978characterization}. The full context graph has $N=2^p$ and $M=2^{p+1}$. Checking a
proposed potential takes one comparison per edge.

\begin{corollary}[Finite-block bound from a vertex potential]
\label{cor:finite_block_certificate}
If $\varphi$ satisfies \eqref{eq:dual_certificate}, then for every $n\ge1$,
\begin{equation}
\label{eq:finite_block_certificate}
    H_*(n)\ge n\lambda-\operatorname{osc}(\varphi),
    \qquad
    \operatorname{osc}(\varphi)=\max_u\varphi(u)-\min_u\varphi(u).
\end{equation}
\end{corollary}

\begin{proof}
Along any length-$n$ path $u_0\to\cdots\to u_n$, summing \eqref{eq:dual_certificate} telescopes to
$\sum_{j=0}^{n-1}c(u_j,x_j)\ge n\lambda+\varphi(u_n)-\varphi(u_0)\ge n\lambda-\operatorname{osc}(\varphi)$.
Taking the minimum over all paths and applying \eqref{eq:block_sandwich} establishes
\eqref{eq:finite_block_certificate} for all three entropy quantities.
\end{proof}

\begin{figure}[tbp]
\centering
\begin{tikzpicture}[
    >=stealth',
    auto,
    node distance=2.7cm,
    context/.style={circle,draw=black,line width=0.8pt,minimum size=1.05cm,
                    font=\sffamily\bfseries},
    unanimous/.style={context,fill=plotBlue!75},
    mixed/.style={context,fill=plotGreen!75},
    optimal/.style={->,very thick,draw=black},
    other/.style={->,semithick,dashed,draw=black!60}
]
    \node[unanimous] (00) {00};
    \node[mixed] (01) [right of=00] {01};
    \node[mixed] (10) [below of=00] {10};
    \node[unanimous] (11) [right of=10] {11};

    \draw[optimal] (00) edge[bend left=15] node[above]{$x=1$} (01);
    \draw[optimal] (01) edge[bend left=15] node[right]{$x=1$} (11);
    \draw[optimal] (11) edge[bend left=15] node[below]{$x=0$} (10);
    \draw[optimal] (10) edge[bend left=15] node[left]{$x=0$} (00);

    \draw[other] (00) edge[loop left] node{$x=0$} (00);
    \draw[other] (11) edge[loop right] node{$x=1$} (11);
    \draw[other] (01) edge[bend right=12] node[above left]{$x=0$} (10);
    \draw[other] (10) edge[bend right=12] node[below right]{$x=1$} (01);
\end{tikzpicture}
\caption{The four contexts of Example~\ref{ex:four_state}. Edge labels give the emitted bit. The solid cycle
maximizes the geometric mean transition probability. Greedy prediction follows the dashed edges between $01$
and $10$ once it reaches either context.}
\label{fig:gbar2_context_graph}
\end{figure}
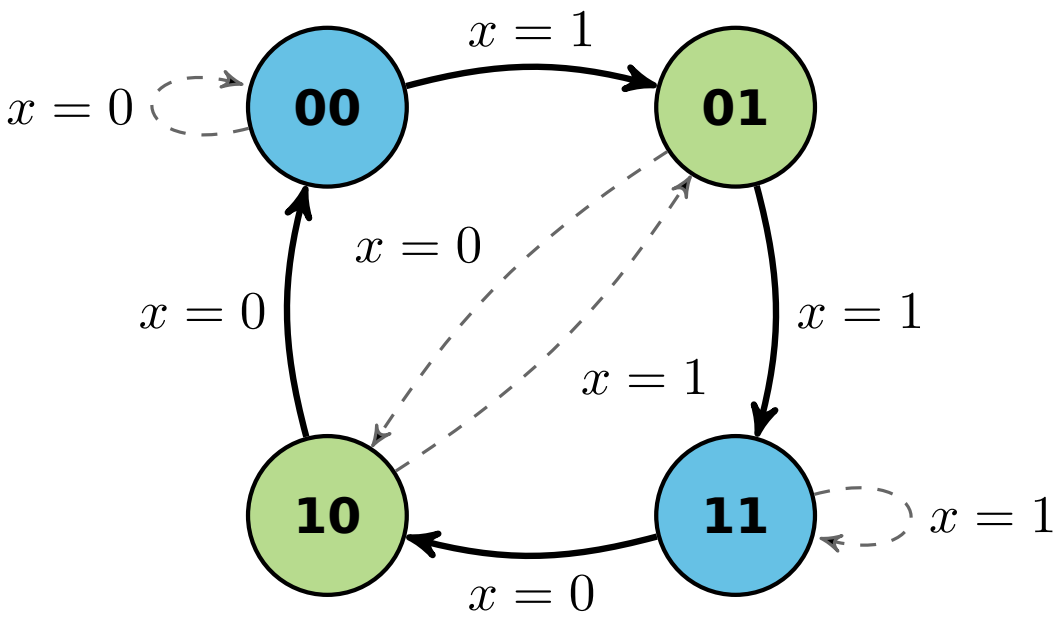

\begin{example}[Greedy and optimal prediction for a gbAR(2) source]
\label{ex:four_state}
The opening example has $\alpha_1=-0.35$, $\alpha_2=-0.25$, and $\beta=0.40$, with transition probabilities
\[
\begin{array}{c|cccc}
u&00&01&10&11\\ \hline
P(0\mid u)&0.20&0.55&0.45&0.80\\
P(1\mid u)&0.80&0.45&0.55&0.20
\end{array}
\]
Every greedy path reaches $01\leftrightarrow10$, where each transition has probability $0.55$. On the cycle
$00\to01\to11\to10\to00$ in Figure~\ref{fig:gbar2_context_graph}, the probabilities alternate between $0.80$
and $0.45$. Their geometric mean is $0.60$.

Set $\varphi(00)=\varphi(11)=0$ and $\varphi(01)=\varphi(10)=\log(3/4)$. Edges leaving a unanimous context for
a mixed one, and those returning, then have adjusted costs
\[
    -\log(0.80)-\log(3/4)=-\log(0.60)
    =-\log(0.45)+\log(3/4).
\]
All other edges have probability $0.55$ or $0.20$ and zero potential difference, so
Lemma~\ref{lem:potential_certificate} and Corollary~\ref{cor:finite_block_certificate} imply
\[
    h_\infty=-\log(0.60),\qquad
    H_*(n)\ge -n\log(0.60)-\log(4/3).
\]
\end{example}

\section{Compatibility of parity rules and bounds on defects}
\label{sec:signed_rules}

\subsection{Periodic sequences and lag compression}
\label{subsec:gbar_constraints}

Although the selector chooses a single rule or a noise bit, the output receives
the weight of every rule it satisfies.

\begin{definition}[Active lags, signs, and defects]
\label{def:active_lags}
For a gbAR($p$) source, the \emph{active-lag set} is
\[
    A=\{i\in\{1,\ldots,p\}:\alpha_i\ne0\}.
\]
Each active lag $i\in A$ carries a \emph{sign bit}
\[
    s_i=\begin{cases}0,&\alpha_i>0\ \text{(copy)},\\
                     1,&\alpha_i<0\ \text{(flip)},\end{cases}
\]
and $s=(s_i)_{i\in A}$ is the \emph{sign vector}. For a binary sequence $y=(y_t)_{t\in\mathbb Z}$, rule $i$ is
\emph{satisfied} at time $t$ if $y_t\oplus y_{t-i}=s_i$. Otherwise rule $i$ has a \emph{defect} at time $t$.
\end{definition}

If $A=\varnothing$, the source is a fair coin and $H_*(n)=n$. Assume henceforth that $A\ne\varnothing$. Since
a defect in rule $i$ subtracts $|\alpha_i|$ from the ceiling $1-\beta/2$, we have
\begin{equation}
\label{eq:noise_floor}
    h_\infty\ge-\log(1-\beta/2).
\end{equation}
We call this bound the \emph{universal noise floor}. It is the Santha-Vazirani
bound~\cite{santha1986generating} with $\delta=\beta/2$. For any $0<\delta\le1/2$, if
\begin{equation}
\label{eq:sv_condition}
    \delta\le P(X_t=1\mid X_{<t})\le1-\delta
\end{equation}
almost surely at every step, then the chain rule bounds every conditional block probability by $(1-\delta)^n$,
and averaging preserves the bound. An independent Bernoulli($1-\delta$) source reaches this limit, whereas a
gbAR source can match it only if all active lag rules hold along a single cycle.

Every directed cycle of length $L$ in the context graph produces a binary sequence of period $L$, and
conversely any periodic binary sequence traces a closed walk in the graph. With indices taken modulo $L$,
Theorem~\ref{thm:cycle_formula} becomes
\begin{equation}
\label{eq:periodic_variational}
    h_\infty=
    \min_{1\le L\le2^p}\min_{y\in\{0,1\}^L}
    \frac1L\sum_{t=0}^{L-1}
    -\log\left(
        \frac{\beta}{2}
        +\sum_{i\in A}|\alpha_i|
        \mathds{1}_{\{y_t\oplus y_{t-i}=s_i\}}
    \right).
\end{equation}

When $d=\gcd(A)>1$, no rule compares bits from different residue classes modulo $d$, so each class can
be optimized on its own time scale.

\begin{proposition}[Active-lag compression]
\label{prop:active_lag_compression}
Let $d=\gcd(A)$ and $m=\max(A)/d$. Replacing each active lag $jd\in A$ by lag $j$, while keeping its sign and
weight unchanged, produces a gbAR($m$) source with the same asymptotic min-entropy rate $h_\infty$.
\end{proposition}

\begin{proof}
Write any periodic word with a period divisible by $d$, repeating the word if necessary. Split it into
subsequences indexed by the $d$ residue classes modulo $d$. Within each subsequence, lag $jd$ becomes lag $j$.
The original mean cost is the average of the $d$ subsequence costs, each at least the minimum for the
compressed source. Conversely, placing the same optimal compressed word on every residue class attains
that minimum in the original source.
\end{proof}

For example, active lags $\{2,6\}$ have $d=2$ and compress to $\{1,3\}$, reducing
an order-six source to order three.

\subsection{Polynomial gcd criterion for compatibility}
\label{subsec:algebraic_floor}

The two flip rules in Example~\ref{ex:four_state} require
\[
    y_t\oplus y_{t-1}=1,\qquad y_t\oplus y_{t-2}=1.
\]
If we add the first equation at times $t$ and $t-1$, we get $y_t\oplus y_{t-2}=0$, which contradicts the
second. In polynomial notation the cancellation is $(1+x)^2=1+x^2$, where $x$ shifts a sequence back one step.

Let $\mathbb F_2=\{0,1\}$ be the field of two elements, $R=\mathbb F_2[x]$ its polynomial ring, and
$V=\mathbb F_2^{\mathbb Z}$ the vector space of bi-infinite binary sequences. Define the shift operator
$\sigma:V\to V$ by $(\sigma y)_t=y_{t-1}$. For a polynomial $g(x)=\sum_{j=0}^Dg_jx^j\in R$ of degree at
most $D$, define its action on $V$ by
\[
    (g(\sigma)y)_t=\sum_{j=0}^Dg_jy_{t-j},
\]
with addition in $\mathbb F_2$. The shift fixes the constant sequence $\mathbf1$, so
\[
    g(\sigma)\mathbf1=g(1)\mathbf1,
\]
where $g(1)\in\mathbb F_2$ is the parity of the number of nonzero terms of $g$.
In this notation, the lag-$i$ rule is
\begin{equation}
\label{eq:lag_equation}
    (1+\sigma^i)y=s_i\mathbf1.
\end{equation}

\begin{lemma}[Polynomial gcds and periodic solutions of binary recurrences]
\label{lem:polynomial_facts}
For positive integers $a,b$,
\[
    \gcd(1+x^a,1+x^b)=1+x^{\gcd(a,b)}.
\]
If $g\in R$ has $g(0)=1$ and degree $D$, then for each $c\in\mathbb F_2$, the equation $g(\sigma)y=c\mathbf1$
has exactly $2^D$ solutions in $V$, all of which are periodic. For an arbitrary nonzero $g\in R$, the count is
$2^{\deg g-r}$, where $x^r$ is the largest monomial dividing $g$, and all solutions are periodic.
\end{lemma}

\begin{proof}
For $a>b$, the identity $1+x^a=x^{a-b}(1+x^b)+(1+x^{a-b})$ in $\mathbb F_2[x]$ reduces the polynomial gcd in
parallel with the Euclidean algorithm on $(a,b)$, which proves the first claim.

If $D=0$, then $g=1$ and the unique solution is $y=c\mathbf1$. When $D\ge1$, both
$g_0=1$ and $g_D=1$, so the recurrence
\[
    y_t+\sum_{j=1}^{D-1}g_jy_{t-j}+y_{t-D}=c
\]
determines $y_t$ uniquely from $(y_{t-1},\ldots,y_{t-D})$ and $y_{t-D}$ uniquely from
$(y_t,\ldots,y_{t-D+1})$. Every block of $D$ consecutive bits therefore extends uniquely to a bi-infinite
solution in $V$, for $2^D$ solutions in total. Because $\sigma$ permutes this finite set, every solution is
periodic. A monomial factor $x^r$ only shifts the time index and leaves the solution set unchanged.
\end{proof}

A parity rule can involve several past bits. Choose $k\ge1$ polynomials
\[
    F_i(x)=1+\sum_{j=1}^pf_{ij}x^j,
    \qquad f_{ij}\in\mathbb F_2,\quad i=1,\ldots,k,
\]
target bits $s_i\in\mathbb F_2$, and weights $w_i>0$ with $\beta=1-\sum_{i=1}^kw_i>0$. At each time,
independently of the past, the source selects rule $i$ with probability $w_i$ and sets the output by
\[
    y_t\oplus\bigoplus_{j=1}^p f_{ij}y_{t-j}=s_i.
\]
With probability $\beta$, the source emits an independent fair bit. This \emph{parity-rule mixture}
has transition probability
\begin{equation}
\label{eq:parity_transition}
    P(X_t=y_t\mid U_t=u)
    =\frac{\beta}{2}+\sum_{i=1}^kw_i
        \mathds{1}_{\{(F_i(\sigma)y)_t=s_i\}},
\end{equation}
where $u=(y_{t-p},\ldots,y_{t-1})$. Every transition probability is at least $\beta/2>0$, so the proof of
Proposition~\ref{prop:gbar_ergodicity} applies without change. A gbAR source is the
special case $F_i(x)=1+x^i$ for $i\in A$.

\begin{theorem}[Noise-floor criterion for parity-rule mixtures]
\label{thm:parity_floor}
Let $G=\gcd(F_1,\ldots,F_k)$ be the monic gcd of the rule polynomials, and set $Q_i=F_i/G$. The
following statements are equivalent.
\begin{enumerate}
    \item The source attains the noise floor $h_\infty=-\log(1-\beta/2)$.
    \item The system $F_i(\sigma)y=s_i\mathbf1$, $i=1,\ldots,k$, has a solution $y\in V$.
    \item There exists $q\in\mathbb F_2$ such that
          \begin{equation}
          \label{eq:parity_criterion}
              s_i=qQ_i(1),\qquad i=1,\ldots,k.
          \end{equation}
\end{enumerate}
When these conditions hold, the number of satisfying bi-infinite sequences is $2^{\deg G}$, where
$G(0)=1$ because $F_i(0)=1$ for each $i$.
\end{theorem}

\begin{proof}
Every edge of the context graph has probability at most $1-\beta/2$, with equality if and only if all $k$
rules hold. By Theorem~\ref{thm:cycle_formula}, $h_\infty=-\log(1-\beta/2)$ if and only if some periodic
sequence satisfies all $k$ rules. Because every solution $y\in V$ of the single rule
$F_1(\sigma)y=s_1\mathbf1$ is already periodic by Lemma~\ref{lem:polynomial_facts},
conditions 1 and 2 are equivalent.

For any solution $y$, put $z=G(\sigma)y$. Then $Q_i(\sigma)z=s_i\mathbf1$ for every $i$. Since the $Q_i$ are
coprime as a family, B\'ezout's identity gives $b_i\in R$ with $\sum_i b_iQ_i=1$.
Applying this identity to $z$ gives
\[
    z=\sum_{i=1}^k b_i(\sigma)Q_i(\sigma)z
      =\left(\sum_{i=1}^k b_i(1)s_i\right)\mathbf1=q\mathbf1,
\]
where $q=\sum_{i=1}^k b_i(1)s_i\in\mathbb F_2$. It follows that
$s_i\mathbf1=Q_i(\sigma)(q\mathbf1)=qQ_i(1)\mathbf1$, establishing \eqref{eq:parity_criterion}.

Conversely, if \eqref{eq:parity_criterion} holds for some $q\in\mathbb F_2$, then every solution of
$G(\sigma)y=q\mathbf1$ satisfies $F_i(\sigma)y=Q_i(\sigma)G(\sigma)y=qQ_i(1)\mathbf1=s_i\mathbf1$ for all $i$,
and Lemma~\ref{lem:polynomial_facts} guarantees that such solutions exist. At least one $Q_i(1)$ must equal
$1$ (otherwise $1+x$ would divide every $Q_i$), so $q$ is unique and the $2^{\deg G}$ solutions of
$G(\sigma)y=q\mathbf1$ exhaust the solution set.
\end{proof}

We call a target vector \emph{compatible} if it satisfies \eqref{eq:parity_criterion} and \emph{frustrated}
otherwise. The test requires a polynomial gcd, division by $G$, and $k$ evaluations at $x=1$. Its cost is
polynomial in the rule degrees. In Example~\ref{ex:four_state}, $G=1+x$, $Q_1=1$, and
$Q_2=1+x$, so compatibility requires $s_2=0$.

For a gbAR source, $F_i(x)=1+x^i$ for $i\in A$. With $d=\gcd(A)$, Lemma~\ref{lem:polynomial_facts} yields
\[
    G(x)=1+x^d,
    \qquad
    Q_i(x)=\frac{1+x^i}{1+x^d}
          =1+x^d+x^{2d}+\cdots+x^{(i/d-1)d},
\]
so $Q_i(1)=(i/d)\bmod2$. The noise floor is attained if and only if some $q\in\{0,1\}$ satisfies
\begin{equation}
\label{eq:gbar_floor_criterion}
    s_i=q\frac{i}{d}\pmod2,
    \qquad i\in A.
\end{equation}
On each residue class modulo $d$, the bits are constant if $q=0$ and alternate if $q=1$. The period thus
divides $d$ or $2d$, respectively. In either case the $d$ initial bits
determine the $2^d$ satisfying sequences.

\begin{example}[A mixture of two parity rules of order two]
\label{ex:three_term}
Take $p=2$, $0<\alpha<1$, $F_1(x)=1+x$, $F_2(x)=1+x+x^2$, equal weights $w_1=w_2=\alpha/2$, and
$\beta=1-\alpha$. Here $G=1$, $F_1(1)=0$, and $F_2(1)=1$, so the compatible targets are those with $s_1=0$.
Consider the frustrated target $(s_1,s_2)=(1,0)$ and set
\[
    c_m=-\log\left(\frac{1-\alpha}{2}+\frac{m\alpha}{2}\right),
    \qquad m=0,1,2.
\]
On the cycle $01\to11\to10\to01$ traced by $011$, rule $2$ always holds and rule $1$ fails once per period.
The satisfaction counts $(2,2,1)$ give a mean cost of $(1+2c_2)/3$ since $c_1=1$. We prove optimality using
Corollary~\ref{cor:weighted_syzygy}.
\end{example}

\subsection{Sign changes under periodic XOR masks}
\label{subsec:gauge_profiles}

A deterministic XOR mask can change the sign vector of a uniform-noise gbAR source without altering any block
entropy. Let $d=\gcd(A)$ and $\eta\in\{0,1\}$. Choose one initial mask bit $r_j\in\{0,1\}$ for each residue
class $j=0,\ldots,d-1$, and extend it to $\mathbb Z$ by
\[
    r_{j+nd}=r_j\oplus\eta(n\bmod2),
    \qquad j=0,\ldots,d-1,\quad n\in\mathbb Z.
\]
For every active lag $i=md$, this mask satisfies
\[
    r_t\oplus r_{t-i}=\eta m\pmod2.
\]
Its period divides $d$ when $\eta=0$ and divides $2d$ when $\eta=1$.

\begin{proposition}[Invariance of block entropies under XOR masks]
\label{prop:gauge_invariance}
For a stationary uniform-noise gbAR source $X$, the masked process $Y_t=X_t\oplus r_t$ is a stationary
uniform-noise gbAR source with the same coefficient magnitudes and sign bits
\begin{equation}
\label{eq:gauge_action}
    s_i'=s_i\oplus\left(\eta\frac{i}{d}\bmod2\right).
\end{equation}
For every $n\ge1$, $X$ and $Y$ have the same block R\'enyi entropies $H_\theta$ for all $\theta\in(0,\infty]$
(defined in Appendix~\ref{subsec:renyi_finite}), as well as the same worst-context and average-conditional
block min-entropies. In particular, all corresponding entropy rates coincide.
\end{proposition}

\begin{proof}
For each active lag $i$, $Y_t\oplus Y_{t-i}=X_t\oplus X_{t-i}\oplus r_t\oplus r_{t-i}$. Because XOR leaves a
fair bit uniform, $Y$ follows a time-independent gbAR transition kernel $P'$ with the same coefficient
magnitudes and sign bits $s_i'$. Let $\nu_t$ be the context distribution of $Y$ at time $t$, and let $L$ be a
period of the mask $r$. Stationarity of $X$ implies $\nu_{t+L}=\nu_t$, while the Markov property gives
$\nu_{t+L}=\nu_t(P')^L$. By Proposition~\ref{prop:gbar_ergodicity}, $P'$ is irreducible and aperiodic, so
$(P')^L$ shares the same unique stationary distribution as $P'$. Therefore $\nu_t$ equals that stationary
distribution for every $t$, and $Y$ is stationary.

At fixed $t$, XOR with the mask permutes the length-$n$ blocks and the starting contexts. Corresponding blocks
and contexts have the same probabilities under $X$ and $Y$, as do corresponding continuations given the
context. All the stated entropies are invariant under these permutations.
\end{proof}

The two sign vectors $s$ and $s\oplus((i/d)\bmod2)_{i\in A}$ form a gauge orbit, and
\eqref{eq:gbar_floor_criterion} says that the noise floor is attained if and only if this orbit
contains the all-positive sign vector.

Let $m_1d$ and $m_2d$ be the two active lags, with $\gcd(m_1,m_2)=1$ and sign bits $s_1$ and $s_2$. By
\eqref{eq:gbar_floor_criterion}, compatibility means that $(s_1,s_2)=q(m_1,m_2)\pmod2$ for some
$q\in\mathbb F_2$. Since $(m_1,m_2)\not\equiv(0,0)\pmod2$, this is equivalent to a zero determinant over
$\mathbb F_2$. The pair is therefore frustrated if and only if
\begin{equation}
\label{eq:two_lag_parity}
    m_1s_2+m_2s_1\equiv1\pmod2.
\end{equation}
At fixed weights, the two frustrated sign patterns form a single gauge orbit and share the same block
entropies. Section~\ref{subsec:two_lag} determines their common asymptotic rate for arbitrary weights.

\subsection{Bounds on defect densities from polynomial relations}
\label{subsec:syzygy_bounds}

A \emph{syzygy} among the rule polynomials $F_1,\ldots,F_k\in R$ is a relation $\sum_{i=1}^k g_iF_i=0$ with
$g_i\in R$. Each monomial of $g_i$ picks out a time shift of rule $i$, and summing those shifted rules modulo
$2$ cancels every data bit $y_t$. If the corresponding target bits sum to $1$, at least one
shifted rule in the window must fail.

For a periodic word $y$ of period $L$, define the defect density of rule $i$ by
\[
    d_i(y)=\frac1L\bigl|\{0\le t<L:(F_i(\sigma)y)_t\ne s_i\}\bigr|.
\]
Write $\|g\|$ for the number of nonzero coefficients (Hamming weight) of a polynomial $g\in R$.

\begin{theorem}[Defect density bound from a syzygy]
\label{thm:syzygy_bound}
Suppose $g_1,\ldots,g_k\in R$ satisfy
\[
    \sum_{i=1}^k g_iF_i=0,\qquad \sum_{i=1}^k g_i(1)s_i=1.
\]
Then every periodic word $y$ obeys
\begin{equation}
\label{eq:syzygy_bound}
    \sum_{i=1}^k\|g_i\|d_i(y)\ge1.
\end{equation}
\end{theorem}

\begin{proof}
Let $e_i=F_i(\sigma)y\oplus s_i\mathbf1\in V$ be the defect indicator of rule $i$, equal to $1$ where rule
$i$ fails. The two hypotheses imply
\[
    \sum_{i=1}^k g_i(\sigma)e_i
    =\sum_{i=1}^k g_i(\sigma)F_i(\sigma)y
     \oplus\sum_{i=1}^k g_i(1)s_i\mathbf1
    =\mathbf1.
\]
At each time $t$, at least one term on the left must be $1$. Over one period of length $L$, every defect of
rule $i$ appears in $\|g_i\|$ shifted terms, so $\sum_{i=1}^k\|g_i\|Ld_i(y)\ge L$, and dividing
by $L$ gives \eqref{eq:syzygy_bound}.
\end{proof}

Every frustrated system has a witness using only two rules. Write $F_i=GQ_i$ as in
Theorem~\ref{thm:parity_floor}, set $v_i=Q_i(1)$, and choose an index $j$ with $v_j=1$ (possible because
$\gcd(Q_1,\ldots,Q_k)=1$). Incompatibility means that $s_i\oplus v_is_j=1$ for some $i\ne j$. Choosing
$g_i=Q_j$, $g_j=Q_i$, and all other $g_r=0$ then satisfies both conditions of Theorem~\ref{thm:syzygy_bound}.
For three or more rules, these pairwise inequalities can underestimate the minimum defect count.

\begin{corollary}[Asymptotic and finite-block bounds from a syzygy]
\label{cor:weighted_syzygy}
For a parity-rule mixture \eqref{eq:parity_transition}, let $P_H=1-\beta/2$, $c_H=-\log P_H$,
and define the single-defect penalties
\[
    \ell_i=-\log\left(1-\frac{w_i}{P_H}\right)>0,
    \qquad i=1,\ldots,k.
\]
Given a syzygy satisfying Theorem~\ref{thm:syzygy_bound}, set $n_i=\|g_i\|$ and
$\delta=\min_{i:n_i>0}\ell_i/n_i$. After dividing all $g_i$ by their largest common monomial factor, let
$W=\max_{i:g_i\ne0}\deg g_i$. With $(z)_+=\max\{z,0\}$ we have
\begin{equation}
\label{eq:weighted_syzygy}
    h_\infty\ge c_H+\delta,
    \qquad H_*(n)\ge nc_H+(n-W)_+\delta\quad(n\ge1).
\end{equation}
\end{corollary}

\begin{proof}
If $D\subseteq\{1,\ldots,k\}$ is the set of defective rules at a step, the transition cost is
$c(D)=-\log(P_H-\sum_{i\in D}w_i)$. Set $t_i=w_i/P_H$. Because $t_i\ge0$ and $\sum_{i\in D}t_i<1$, induction
on $|D|$ shows that $1-\sum_{i\in D}t_i\le\prod_{i\in D}(1-t_i)$, and taking negative logarithms leaves
\[
    c(D)-c_H\ge\sum_{i\in D}\ell_i.
\]
Along any cycle of mean cost $\overline c$, averaging this bound and applying Theorem~\ref{thm:syzygy_bound}
gives $\overline c-c_H\ge\sum_i\ell_i d_i\ge\delta\sum_i n_i d_i\ge\delta$. Taking the minimum
over all cycles proves the rate bound.

For a finite block at times $1,\ldots,n$, let $N_i$ count the defects of rule $i$ inside the block. At every
time $t\in\{W+1,\ldots,n\}$, the syzygy identity involves only defects in $\{1,\ldots,n\}$. There are
$(n-W)_+$ such windows, and each defect of rule $i$ falls into at most $n_i$ of them, so
$\sum_i n_iN_i\ge(n-W)_+$. Every starting context and continuation therefore has path cost at least
$nc_H+\sum_i\ell_iN_i\ge nc_H+(n-W)_+\delta$, and \eqref{eq:block_sandwich} extends the
bound to all three block min-entropies.
\end{proof}

We can impose several covering inequalities at once. Let $N_{ji}=\|g_i^{(j)}\|$ count the terms for rule $i$
in witness $j$. Every periodic word has a defect vector $d$ satisfying $Nd\ge\boldsymbol1$, so
\begin{equation}
\label{eq:syzygy_lp}
    h_\infty\ge c_H+
    \min_{\substack{d\in[0,1]^k\\Nd\ge\boldsymbol1}}
       \sum_{i=1}^k\ell_i d_i,
\end{equation}
where $\boldsymbol1$ has one entry per witness, all equal to one.

Corollary~\ref{cor:weighted_syzygy} is tight for the three-term parity rule of Example~\ref{ex:three_term}.
With $g_1=1+x+x^2$ and $g_2=1+x$, we have $g_1F_1+g_2F_2=0$ and $3d_1+2d_2\ge1$. Because $c_H=c_2$ and
$\ell_1=\ell_2=1-c_2$, Corollary~\ref{cor:weighted_syzygy} gives
\[
    h_\infty\ge c_2+\frac{1-c_2}{3}=\frac{1+2c_2}{3},
\]
which $011$ attains. Equality requires $d_2=0$ and $d_1=1/3$.

\section{Min-entropy rates for prescribed lag and sign patterns}
\label{sec:families}

\subsection{Nonnegative coefficients, single lags, and alternating signs}

Consider a nonnegative gbAR($p$) source ($\alpha_i\ge0$ for all $i$) with general Bernoulli($\epsilon$) noise,
$0\le\epsilon\le1$, and noise weight $\beta>0$. With total structured weight
$|\boldsymbol\alpha|=\sum_{i=1}^p|\alpha_i|$,
\begin{equation}
\label{eq:positive_general}
    h_\infty
    =-\log\left(
        |\boldsymbol\alpha|
        +\beta\max\{\epsilon,1-\epsilon\}
      \right).
\end{equation}
Choose the constant context $0^p$ or $1^p$ corresponding to a most likely noise bit. Its self-loop attains the
largest possible transition probability $|\boldsymbol\alpha|+\beta\max\{\epsilon,1-\epsilon\}$. For
$\epsilon\in(0,1)$, the graph is strongly connected, so Theorem~\ref{thm:cycle_formula} gives
\eqref{eq:positive_general}. For $\epsilon=0$ or $1$, this context is absorbing and reachable from every state
in $p$ noise steps. The stationary source is then constant and $h_\infty=0$. With uniform noise
($\epsilon=1/2$), the rate attains the noise floor even if the maximum transition
probability depends on the context.

Under uniform noise, a single active lag always satisfies
\eqref{eq:gbar_floor_criterion} regardless of its sign, so
\begin{equation}
\label{eq:single_lag}
    h_\infty=-\log(1-\beta/2).
\end{equation}
The full R\'enyi curve for this case appears in Appendix~\ref{app:examples}.

For balanced alternating signs with $0<\alpha<1$, take
\begin{equation}
\label{eq:alternating_sign_definition}
    \alpha_i=(-1)^{p-i}\frac{\alpha}{p},
    \qquad \beta=1-\alpha.
\end{equation}
For even $p$, the sign bits are $s_i=i\bmod2$, so \eqref{eq:gbar_floor_criterion} holds with $d=q=1$ and the
alternating period-two word attains
\begin{equation}
\label{eq:even_alternating}
    h_\infty=-\log\left(\frac{1+\alpha}{2}\right).
\end{equation}
For odd $p$, the gauge transformation \eqref{eq:gauge_action} with $\eta=1$ maps this family to the balanced
negative gbAR($p$) source, so both families share the same block min-entropies and asymptotic rate.

\subsection{Sources with two active lags}
\label{subsec:two_lag}

By Proposition~\ref{prop:active_lag_compression}, it suffices to consider coprime active lags $a<b$ with
weights $\gamma_a,\gamma_b>0$, noise weight $\beta=1-\gamma_a-\gamma_b>0$, and sign bits $s_a,s_b$. Each edge
of the context graph incurs one of four costs depending on the subset of satisfied rules,
\[
    w_\emptyset=-\log\frac{\beta}{2},\quad
    w_a=-\log\left(\gamma_a+\frac{\beta}{2}\right),\quad
    w_b=-\log\left(\gamma_b+\frac{\beta}{2}\right),\quad
    w_{ab}=-\log\left(1-\frac{\beta}{2}\right).
\]
The subscript lists the rules that hold. For example, an edge of cost $w_a$
satisfies rule $a$ and violates rule $b$.

\begin{corollary}[Defect densities for two incompatible lag rules]
\label{cor:frustration_inequality}
Let the active lags be coprime integers $a<b$ with sign bits $s_a,s_b$ satisfying the frustration condition
$as_b+bs_a\equiv1\pmod2$ of \eqref{eq:two_lag_parity}. Then every periodic word $y$ satisfies
\begin{equation}
\label{eq:frustration_inequality}
    b\,d_a(y)+a\,d_b(y)\ge1 .
\end{equation}
\end{corollary}

\begin{proof}
For $F_a=1+x^a$ and $F_b=1+x^b$, the polynomials
\[
    g_a=\frac{1+x^b}{1+x}=1+x+\cdots+x^{b-1},
    \qquad
    g_b=\frac{1+x^a}{1+x}=1+x+\cdots+x^{a-1}
\]
satisfy $g_aF_a+g_bF_b=0$ in $\mathbb F_2[x]$. Their term counts are $\|g_a\|=b$ and $\|g_b\|=a$, and their
target parity is $g_a(1)s_a+g_b(1)s_b=bs_a+as_b=1$. The result follows from Theorem~\ref{thm:syzygy_bound}.
\end{proof}

\begin{lemma}[Periodic words with one defect in every $b$ consecutive steps]
\label{lem:one_defect}
Let the coprime pair $(a,b)$ with signs $(s_a,s_b)$ be frustrated. Then there exists a periodic word that
satisfies rule $b$ at every time and violates rule $a$ at exactly one time in every $b$ consecutive steps,
with period dividing $2b$. The same holds with $a$ and $b$ exchanged.
\end{lemma}

\begin{proof}
By Lemma~\ref{lem:polynomial_facts}, the set $Y=\{y\in V:(1+\sigma^b)y=s_b\mathbf1\}$ contains $2^b$
sequences. Send each $y\in Y$ to its rule-$a$ defect sequence $u=(1+\sigma^a)y\oplus s_a\mathbf1$. Because
rule $b$ never fails on $Y$, the syzygy of Corollary~\ref{cor:frustration_inequality} forces
\[
    u_t+u_{t-1}+\cdots+u_{t-b+1}=1\pmod2
\]
at every time $t$. Adding this identity at times $t$ and $t-1$ shows that $u_t=u_{t-b}$, so every image $u$
has period $b$ and odd Hamming weight per period.

Two sequences $y,y'\in Y$ have the same image if and only if $z=y\oplus y'$ satisfies
$(1+\sigma^a)z=(1+\sigma^b)z=0$. Since $\gcd(1+x^a,1+x^b)=1+x$, the common kernel consists of the two constant
sequences. Each image has two preimages. The $2^{b-1}$ images thus exhaust the odd-weight binary $b$-tuples,
including those with a single $1$. Every preimage satisfies $y_{t+b}=y_t\oplus s_b$, so its period divides
$2b$. Interchanging $a$ and $b$ proves the other claim.
\end{proof}

\begin{theorem}[Min-entropy rate for two coprime lags]
\label{thm:two_lag_master}
If the sign pattern is compatible, then $h_\infty=w_{ab}$. If it is frustrated, then
\begin{equation}
\label{eq:two_lag_master}
    h_\infty
    =\min\left\{
        \frac{(a-1)w_{ab}+w_a}{a},\;
        \frac{(b-1)w_{ab}+w_b}{b}
      \right\}.
\end{equation}
\end{theorem}

\begin{proof}
The compatible case is Theorem~\ref{thm:parity_floor}. In the frustrated case, the single-defect penalties in
Corollary~\ref{cor:weighted_syzygy} are
\[
    \ell_a=w_b-w_{ab},\qquad \ell_b=w_a-w_{ab},
\]
and the syzygy of Corollary~\ref{cor:frustration_inequality} has term counts $n_a=b$ and $n_b=a$.
Corollary~\ref{cor:weighted_syzygy} therefore bounds the rate below by
\[
    h_\infty\ge w_{ab}+
    \min\left\{\frac{w_b-w_{ab}}b,\frac{w_a-w_{ab}}a\right\}.
\]
The words in Lemma~\ref{lem:one_defect} attain both candidate costs. Preserving rule $b$ gives one edge of
cost $w_b$ and $b-1$ edges of cost $w_{ab}$ every $b$ steps. Preserving rule $a$ gives the other cost.
\end{proof}

By Lemma~\ref{lem:one_defect}, $h_\infty-w_{ab}\le(w_b-w_{ab})/b$. At fixed weights the gap tends to zero as
the compressed lag $b$ grows. Multiplying both lags by a common factor leaves $h_\infty$ unchanged. For the
compressed source the witness has width $W=b-1$, so Corollary~\ref{cor:weighted_syzygy} gives
\[
    H_*(n)\ge nw_{ab}+(n-b+1)_+(h_\infty-w_{ab}).
\]

\subsubsection{Order-two phase boundary for negative coefficients}

Set $\alpha_1=-\gamma_1$ and $\alpha_2=-\gamma_2$ with $\gamma_1,\gamma_2>0$, $\gamma_1+\gamma_2<1$, and
$\beta=1-\gamma_1-\gamma_2$. With $w_1=-\log(\gamma_1+\beta/2)$, $w_2=-\log(\gamma_2+\beta/2)$, and
$w_{12}=-\log(1-\beta/2)$, Theorem~\ref{thm:two_lag_master} at $(a,b)=(1,2)$ gives
\begin{equation}
\label{eq:negative_order_two}
    h_\infty
    =\min\left\{w_1,\frac{w_{12}+w_2}{2}\right\}.
\end{equation}
The alternating cycle $01\leftrightarrow10$ attains the first branch. The period-four cycle
$00\to01\to11\to10\to00$ attains the second by satisfying lag $2$ at every step and lag $1$ half the time. To
verify \eqref{eq:negative_order_two} directly with Lemma~\ref{lem:potential_certificate}, set
$\varphi(00)=\varphi(11)=0$ and $\varphi(01)=\varphi(10)=\vartheta$. Take $\vartheta=w_1-w_2$ on the first
branch and $\vartheta=(w_{12}-w_2)/2$ on the second.

\begin{figure}[!htbp]
\centering
\includegraphics[width=0.65\textwidth]{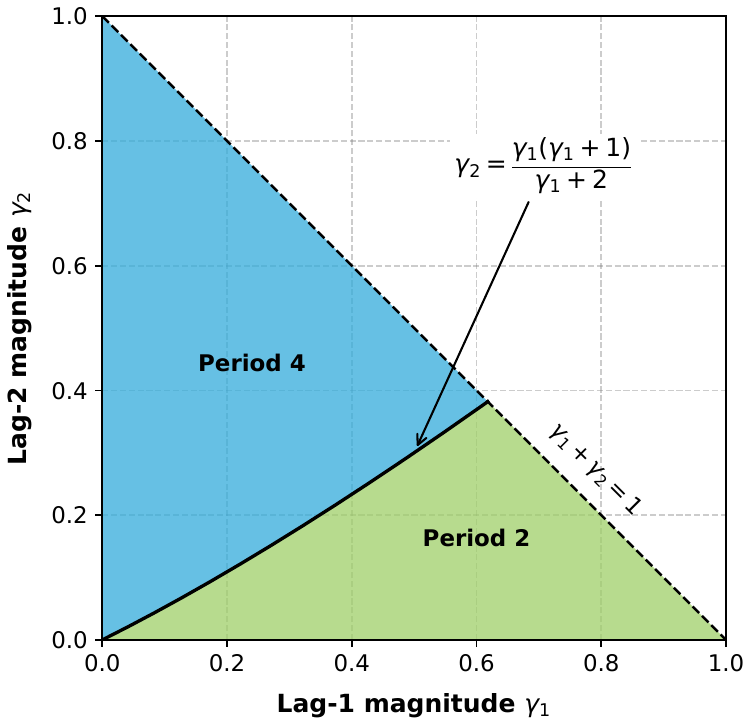}
\caption{For two negative coefficients of magnitudes $\gamma_1,\gamma_2$, the period-two and period-four
cycles have equal cost on the curve \eqref{eq:order_two_boundary}. The diagonal
$\gamma_1+\gamma_2=1$ marks zero noise.}
\label{fig:order_two_phase_diagram}
\end{figure}

The two branches meet when
\[
    (\gamma_1+\beta/2)^2=(\gamma_1+\gamma_2+\beta/2)(\gamma_2+\beta/2),
\]
which simplifies to
\begin{equation}
\label{eq:order_two_boundary}
    \gamma_2=\frac{\gamma_1(\gamma_1+1)}{\gamma_1+2}.
\end{equation}
The alternating cycle is optimal below the curve in Figure~\ref{fig:order_two_phase_diagram}, and the
period-four cycle is optimal above it.

In the balanced case $\gamma_1=\gamma_2=\alpha/2$ ($0<\alpha<1$), we have $w_1=w_2=1$
and $w_{12}=-\log((1+\alpha)/2)$, so
\begin{equation}
\label{eq:balanced_order_two}
    h_\infty
    =\frac12\left[1-
      \log\left(\frac{1+\alpha}{2}\right)\right].
\end{equation}
By \eqref{eq:two_lag_parity}, both sign choices with $\alpha_2>0$ reach the noise floor. When $\alpha_2<0$,
flipping the sign of $\alpha_1$ leaves the rate unchanged by Proposition~\ref{prop:gauge_invariance}, so
\eqref{eq:negative_order_two} applies for either sign of $\alpha_1$ once $\gamma_i=|\alpha_i|$.

On the boundary \eqref{eq:order_two_boundary}, optimal paths can combine cycles of lengths two and three.
Appendix~\ref{app:examples} derives the resulting corrections to the finite-block
min-entropies and the large-order R\'enyi rate.

\subsubsection{Two lags of equal weight}

For a frustrated pair with equal weights $\gamma_a=\gamma_b$, we have $w_a=w_b>w_{ab}$, so the cheaper branch
in \eqref{eq:two_lag_master} preserves the larger lag $b$ and violates rule $a$ once every $b$ steps, giving
\begin{equation}
\label{eq:balanced_two_lag}
    h_\infty=w_{ab}+\frac{w_a-w_{ab}}{b}.
\end{equation}
In particular, place equal negative coefficients $-\gamma$ ($0<\gamma<1/2$) at the endpoint lags $1$ and
$p\ge2$, so $\beta=1-2\gamma$ and $w_a=-\log(\gamma+\beta/2)=1$. Set $w_H=w_{ab}=-\log(1-\beta/2)$. By
\eqref{eq:two_lag_parity} the pair is frustrated if and only if $p$ is even, in which case
\begin{equation}
\label{eq:dual_endpoint}
    h_\infty=\frac{(p-1)w_H+1}{p}
    \qquad(p\ \text{even}),
\end{equation}
whereas odd $p$ attains the noise floor $w_H$. For even $p$, the period-$2p$ word
\[
    (10)^{p/2-1}\,11\,(01)^{p/2-1}\,00
\]
satisfies lag $p$ throughout and violates lag $1$ once every $p$ steps, as in Lemma~\ref{lem:one_defect}.
Thus $h_\infty\to w_H$ as $p\to\infty$.

\section{Cycle profiles and balanced negative gbAR sources}
\label{sec:balanced}

\subsection{Cycle profiles, weak coupling, and Max-Cut}
\label{subsec:profiles}

The densities $d_i$ count violations separately. To recover the cost of simultaneous violations, record the
set of rules satisfied at each step. For a periodic gbAR word $y$, let
\[
    B_t(y)=\{i\in A:y_t\oplus y_{t-i}=s_i\}
\]
be the set of active rules satisfied at time $t$, and let $\rho_B$ be the fraction of steps in a period where
$B_t(y)=B$. Denote by $\mathcal P_{A,s}$ the convex hull of all cycle profiles $\rho=(\rho_B)_{B\subseteq A}$.
Because it suffices to consider the finitely many simple cycles of the context graph, $\mathcal P_{A,s}$
is a finite polytope.

\begin{proposition}[Minimization over the cycle profile polytope]
\label{prop:profile_formula}
Set
\[
    c_B=-\log\left(\frac{\beta}{2}
          +\sum_{i\in B}|\alpha_i|\right).
\]
Then
\begin{equation}
\label{eq:profile_formula}
    h_\infty
    =\min_{\rho\in\mathcal P_{A,s}}
      \sum_{B\subseteq A}\rho_Bc_B.
\end{equation}
\end{proposition}

\begin{proof}
A cycle with profile $\rho$ has mean cost $\sum_B\rho_Bc_B$, and a linear functional attains the same minimum
over the cycle profiles as over their convex hull $\mathcal P_{A,s}$. The formula then follows
from Theorem~\ref{thm:cycle_formula}.
\end{proof}

In a balanced family with $k=|A|$, total structured weight $0<\alpha<1$, and equal weights
$|\alpha_i|=\alpha/k$, the edge cost depends only on the number $m=|B|$ of satisfied rules,
\[
    c_m(\alpha)=-\log\left(\frac{1-\alpha}{2}
                         +\frac{m\alpha}{k}\right).
\]
Let $\rho_m$ be the fraction of edges with $m$ satisfied rules, and let $\mathcal Q_{A,s}$ be the projection
of $\mathcal P_{A,s}$ onto count profiles $(\rho_0,\ldots,\rho_k)$. Define the minimum average defect count by
\[
    D^*(A,s)=\min_{\rho\in\mathcal Q_{A,s}}
             \sum_{m=0}^k\rho_m(k-m).
\]
Let $\underline c_\alpha(x)$ be the piecewise-linear interpolation of the discrete convex sequence
$m\mapsto c_m(\alpha)$ on $[0,k]$. Every feasible count profile satisfies
\begin{equation}
\label{eq:defect_convex_bound}
    \sum_{m=0}^k\rho_m c_m(\alpha)
    \ge \underline c_\alpha\!\left(k-D^*(A,s)\right),
\end{equation}
because Jensen's inequality bounds the left side below by $\underline c_\alpha(\sum_m m\rho_m)$, while
$\sum_m m\rho_m\le k-D^*(A,s)$ and $\underline c_\alpha$ is decreasing. For $\alpha>0$, equality in
\eqref{eq:defect_convex_bound} holds exactly when $\sum_m m\rho_m=k-D^*(A,s)$ and $\rho$ is supported on
$\lfloor k-D^*(A,s)\rfloor$ and $\lceil k-D^*(A,s)\rceil$. At orders three and four the optimal cycles satisfy
both conditions. At order five the optimal profile uses three counts, so the bound is strict
(Section~\ref{subsec:negative_three_five}).

At weak coupling ($\alpha\to0$), expanding $c_m(\alpha)$ uniformly over $m\in\{0,\ldots,k\}$ gives
\[
    c_m(\alpha)
    =1-\left(\frac{2m}{k}-1\right)\frac{\alpha}{\ln2}
     +O(\alpha^2).
\]
Minimizing the linear term in \eqref{eq:profile_formula} amounts to minimizing the mean defect count. Thus
\begin{equation}
\label{eq:weak_coupling}
    h_\infty(\alpha)
    =1-\left(1-\frac{2D^*(A,s)}{k}\right)
       \frac{\alpha}{\ln2}+O(\alpha^2).
\end{equation}

For $p$ equally weighted negative lags, write $D_p^*=D^*(\{1,\ldots,p\},(1,\ldots,1))$. Form the circulant
multigraph $\Gamma_{L,p}$ on $\mathbb Z/L\mathbb Z$ with one edge $\{t-i,t\}$ for each
$t\in\mathbb Z/L\mathbb Z$ and $i=1,\ldots,p$. A binary word $y$ of period $L$ colors the vertices. An edge
crosses the cut precisely when its endpoints differ in color. Parallel edges count separately and loops
contribute zero. If $m_t$ counts disagreements between $y_t$ and the $p$ preceding bits, then
$\operatorname{cut}_{\Gamma_{L,p}}(y)=\sum_{t=0}^{L-1}m_t$ and
\begin{equation}
\label{eq:maxcut_defect}
    D_p^*=p-\max_{1\le L\le2^p}\frac1L
             \operatorname{MaxCut}(\Gamma_{L,p}).
\end{equation}
Cycle decomposition with edge cost $p-m_t$ gives the same maximum over all $L\ge1$. Repeating a word until
$L>2p$ preserves the cut per step and makes $\Gamma_{L,p}$ the simple $p$th power of a cycle. The uncut edges
are exactly the equal-bit pairs at distances $1$ through $p$ counted by D\k{e}bski et
al.~\cite[Proposition~6 and Table~2]{debski2017sequences}. Thus $D_p^*$ equals
their minimum normalized weight $a_p$.

For two negative lags $a<b$, retain only the edges at distances $a$ and $b$. Poljak and
Turz\'ik~\cite{poljak1992max} studied distances $1$ and $r$ on a cycle of fixed length. Suppose the period is
free and the lags are coprime. If $a+b$ is even, both lags are odd and the alternating word cuts every edge.
If $a+b$ is odd, \eqref{eq:frustration_inequality} gives $d_a+d_b\ge1/b$. Lemma~\ref{lem:one_defect} attains
equality, so the maximum cut fraction is $1-1/(2b)$.

With three rules, the two-lag inequalities in \eqref{eq:syzygy_lp} can leave a gap. For the balanced negative
gbAR(3) source, the frustrated pairs $(1,2)$ and $(2,3)$ give
\[
    2d_1+d_2\ge1,
    \qquad
    3d_2+2d_3\ge1,
\]
which admit the fractional solution $d_1=d_2=1/3$, $d_3=0$ with total defect density $2/3$. The minimum over
periodic words is $D_3^*=1$~\cite[Table~2]{debski2017sequences}, as follows also by expanding
Proposition~\ref{prop:negative_three_four} at $\alpha=0$ and comparing with \eqref{eq:weak_coupling}.

\subsection{Exact rates for balanced negative sources of orders three to five}
\label{subsec:negative_three_five}

For the balanced negative family,
\[
    \alpha_i=-\frac{\alpha}{p},
    \qquad \beta=1-\alpha,
\]
with $0<\alpha<1$, the transition probability depends only on the number $m$ of past bits in the context that
disagree with the emitted bit. Write
\begin{equation}
\label{eq:balanced_cost}
    P_m=\frac{1-\alpha}{2}+\frac{m\alpha}{p},
    \qquad c_m=-\log P_m.
\end{equation}
\begin{proposition}[Balanced negative gbAR(3) and gbAR(4) rates]
\label{prop:negative_three_four}
For the balanced negative gbAR($p$) source with $0<\alpha<1$,
\begin{align}
    p=3:&\qquad
    h_\infty=c_2
    =-\log\left(\frac{3+\alpha}{6}\right),
    \label{eq:negative_order_three}\\
    p=4:&\qquad
    h_\infty=\frac{1+2c_3}{3},
    \qquad
    c_3=-\log\left(\frac{2+\alpha}{4}\right).
    \label{eq:negative_order_four}
\end{align}
\end{proposition}

\begin{proof}
\textit{Order three.}
The periodic word $0011$ has $m=2$ disagreements at every step, giving the upper bound $h_\infty\le c_2$. For
the lower bound, define a potential $\varphi$ equal to $c_2-c_3$ on the unanimous contexts $000$ and $111$,
and $0$ on the remaining six contexts. The $16$ edge inequalities of Lemma~\ref{lem:potential_certificate}
fall into four classes, listed below.
\begin{center}
\small
\begin{tabular}{ccc}
\toprule
Source and target & Disagreement count & Required inequality\\
\midrule
unanimous $\to$ unanimous & $0$ & $c_0\ge c_2$\\
unanimous $\to$ non-unanimous & $3$ & $c_3+(c_2-c_3)=c_2$\\
non-unanimous $\to$ non-unanimous & $1$ or $2$ & $c_1,c_2\ge c_2$\\
non-unanimous $\to$ unanimous & $1$ & $c_1+c_3-c_2\ge c_2$\\
\bottomrule
\end{tabular}
\end{center}
The first three rows follow from $c_0>c_1>c_2>c_3$, and the last is $c_1+c_3\ge2c_2$, or equivalently
$P_1P_3\le P_2^2$. Expanding in $\alpha$ gives
\[
    P_2^2-P_1P_3=\frac{\alpha^2}{9}>0.
\]
All four classes therefore meet the potential inequality with $\lambda=c_2$, matching the cost of $0011$.

\textit{Order four.}
The period-six cycle
\[
0001\to0011\to0111\to1110\to1100\to1000\to0001
\]
has disagreement counts $(3,2,3,3,2,3)$. Since $c_2=1$, its mean cost is
$(1+2c_3)/3$, which establishes the upper bound.

At integer arguments, convexity keeps the costs on or above the secant line through $(2,1)$ and $(3,c_3)$, so
\begin{equation}
\label{eq:p4_supporting_line}
    c_m\ge1+(m-2)(c_3-1),
    \qquad m=0,\ldots,4.
\end{equation}
For an edge $u\xrightarrow{x}v$, let $m(u,x)$ count the bits of $u$ that differ from $x$. In lexicographic
context order $0000,0001,\ldots,1111$, define the integer vector
\[
\Phi=(0,-4,-1,-5,\;0,-2,-3,-3,\;-3,-3,-2,0,\;-5,-1,-4,2).
\]
Checking all $32$ edges confirms that every transition $u\xrightarrow{x}v$ satisfies
\begin{equation}
\label{eq:p4_integer_certificate}
    3m(u,x)+\Phi(v)-\Phi(u)\le8.
\end{equation}
For instance, the two edges from $0001$ give $3-1+4=6$ and $9-5+4=8$ on the left. Summing
\eqref{eq:p4_integer_certificate} around a cycle of length $L$ cancels the $\Phi$ terms, leaving
$3\sum m\le8L$. Thus $\overline m\le8/3$.

Averaging \eqref{eq:p4_supporting_line} around the same cycle and using $c_3-1<0$ then yields
\[
    \overline c
    \ge1+(\overline m-2)(c_3-1)
    \ge1+\frac23(c_3-1)
    =\frac{1+2c_3}{3}.
\]
Because the period-six cycle achieves this bound, equality holds.
\end{proof}

At order four the optimal cycle uses only the adjacent counts $m=2$ and $m=3$, where the secant bound is
exact. At order five the word $00001111$ uses three counts, $m=2,3,4$. A second integer certificate relates
the mean $\mathbb E m$ to the expected excess $\mathbb E(m-3)_+$.

\begin{proposition}[Balanced negative gbAR(5) rate]
\label{prop:negative_five}
For the balanced negative gbAR(5) source with $0<\alpha<1$, the periodic word $00001111$ attains
\begin{equation}
\label{eq:negative_order_five}
    h_\infty=\frac{c_2+c_3+2c_4}{4}.
\end{equation}
\end{proposition}

\begin{proof}
Let $m$ be the disagreement count at a uniformly chosen position of an arbitrary periodic word, and set
$\mu=\mathbb E m$ and $\tau=\mathbb E(m-3)_+$. We claim that
\begin{equation}
\label{eq:p5_profile_constraints}
    \mu\le\frac{13}{4},\qquad \tau\ge2(\mu-3).
\end{equation}
Both hold with equality for $00001111$, whose disagreement counts are $2$, $3$, and $4$ with
frequencies $1/4$, $1/4$, and $1/2$.

To prove \eqref{eq:p5_profile_constraints}, define integer potentials $A$ and $B$ on $\mathcal C_5$ (oldest
bit first) by assigning each context and its bitwise complement the entries below,
and setting $A=B=0$ everywhere else.
\begin{center}
\small
\begin{tabular}{lrr}
\toprule
Context (and its bitwise complement) & $A$ & $B$\\
\midrule
$00000$ & 10 & 3\\
$00001,\ 00010,\ 00100,\ 01000$ & 3 & 1\\
$01111$ & 6 & 2\\
$00111$ & 1 & 0\\
\bottomrule
\end{tabular}
\end{center}
Checking all $64$ edges $u\xrightarrow{x}v$ verifies that
\begin{align}
    4m(u,x)+A(v)-A(u)&\le13,\notag\\
    2m(u,x)-(m(u,x)-3)_++B(v)-B(u)&\le6.
\label{eq:p5_integer_certificates}
\end{align}
Around any directed cycle the potential differences cancel, which yields \eqref{eq:p5_profile_constraints}.

Set $d=c_3-c_2$ and $e=c_2+c_4-2c_3>0$. By discrete convexity, the two secants joining $(2,c_2)$ to $(3,c_3)$
and $(3,c_3)$ to $(4,c_4)$ give the bound
\begin{equation}
    c_m\ge c_3+d(m-3)+e(m-3)_+,\qquad m=0,\ldots,5,
\label{eq:p5_two_slopes}
\end{equation}
with equality at $m\in\{2,3,4\}$. Taking expectations in \eqref{eq:p5_two_slopes} and using the second
inequality in \eqref{eq:p5_profile_constraints} gives
\[
    \mathbb E c_m\ge c_3+(d+2e)(\mu-3).
\]
To use the upper bound on $\mu$, we first determine the sign of its coefficient. Writing $z=P_3=(5+\alpha)/10$
and $t=\alpha/5$ gives $P_2=z-t$, $P_4=z+t$, and
\[
    P_2P_4^2-P_3^3=t(z^2-zt-t^2)
                  =\frac{t(5-\alpha^2)}{20}>0,
\]
so $d+2e=c_2+2c_4-3c_3<0$. Using $\mu\le13/4$ therefore gives
\[
    \mathbb E c_m\ge c_3+\frac{d+2e}{4}
                   =\frac{c_2+c_3+2c_4}{4}.
\]
The word $00001111$ attains equality in \eqref{eq:p5_profile_constraints} and uses only counts in
$\{2,3,4\}$, so it attains the rate bound.
\end{proof}

The sign of $c_2+2c_4-3c_3$ depends on the choice of cost. To see why, let $D_y=5-m$ be the defect count at a
uniformly chosen position of a periodic word $y$. The sorted counts are $(1,1,2,2,2,2,3)$ for $0000111$ and
$(1,1,1,1,2,2,3,3)$ for $00001111$. The equal-run word has a smaller mean defect count ($7/4$ versus $13/7$)
but a larger expected excess above two,
\[
    \mathbb E(D_{00001111}-2)_+=\frac14
    >\frac17=\mathbb E(D_{0000111}-2)_+.
\]
The increasing convex functions $D$ and $(D-2)_+$ rank the words differently in expectation. Hence the defect
distributions are incomparable in the increasing-convex order~\cite{shaked2007stochastic}. For the
logarithmic cost, the comparison reduces to
\[
    \frac{c_2+c_3+2c_4}{4}<\frac{c_2+4c_3+2c_4}{7}
    \quad\Longleftrightarrow\quad c_2+2c_4<3c_3.
\]
The sign calculation above proves this inequality. Convexity alone would not suffice.

\subsection{Mean cost of the periodic word \texorpdfstring{$0^R1^R$}{0\textasciicircum R1\textasciicircum R}}
\label{subsec:two_run}

For $p\ge2$, consider the periodic two-run word $0^R1^R$ with integer run length $R$ satisfying
$\lfloor p/2\rfloor+1\le R\le p$. During either run of length $R$, the disagreement count equals $R$ at
$p-R+1$ steps and takes each integer value from $p-R+1$ to $R-1$ exactly once. Its mean cost is therefore
\begin{equation}
\label{eq:two_run_cost}
    H_{p,R}(\alpha)
    =\frac{
       \displaystyle\sum_{m=p-R+1}^{R-1}c_m(\alpha)
       +(p-R+1)c_R(\alpha)}{R},
\end{equation}
where $c_m(\alpha)$ is given by \eqref{eq:balanced_cost}. For instance, at $p=5$ and $R=4$, the disagreement
counts during each half of $00001111$ are $(4,4,3,2)$, and
\eqref{eq:two_run_cost} recovers $(c_2+c_3+2c_4)/4$.

Averaging the counts over one run gives
\begin{equation}
\label{eq:two_run_mean}
    \overline m_{p,R}
    =2p+1-R-\frac{p(p+1)}{2R}.
\end{equation}
Successive means differ by
\[
    \overline m_{p,R+1}-\overline m_{p,R}
    =-1+\frac{p(p+1)}{2R(R+1)}.
\]
The first admissible $R$ for which this difference is nonpositive maximizes $\overline m_{p,R}$. The
corresponding weak-coupling optimizer is
\begin{equation}
\label{eq:two_run_weak_optimizer}
    R_{\mathrm{wc}}(p)
    =\left\lceil
       \frac{\sqrt{1+2p(p+1)}-1}{2}
      \right\rceil,
\end{equation}
with a tie at $R_{\mathrm{wc}}(p)+1$ precisely when $R_{\mathrm{wc}}(R_{\mathrm{wc}}+1)=p(p+1)/2$, and
$R_{\mathrm{wc}}(p)/p\to1/\sqrt2$ as $p\to\infty$.

D\k{e}bski et al.~\cite[Eq.~(4)]{debski2017sequences} conjectured that an equal-run word minimizes the mean
number of defects for every $p$, with count per step
\[
    p-\overline m_{p,R}
       =\frac{\binom R2+\binom{p-R+1}2}{R}.
\]
Their range also includes $R=p+1$ and, for even $p$, $R=p/2$. The successive-difference formula shows that
neither endpoint improves the minimum for $p\ge2$. We conjecture that equal runs also minimize the logarithmic
cost. Since all branches equal $1$ at $\alpha=0$, taking the right derivative of the proposed envelope there
and using \eqref{eq:weak_coupling} would recover the count conjecture.

\begin{conjecture}[Optimality of a periodic word of the form $0^R1^R$]
\label{conj:two_run}
For every $p\ge2$ and $0<\alpha<1$, the balanced negative gbAR($p$) source satisfies
\begin{equation}
\label{eq:two_run_conjecture}
    h_\infty(\alpha)
    =\min_{\lfloor p/2\rfloor+1\le R\le p}
      H_{p,R}(\alpha).
\end{equation}
\end{conjecture}

\begin{figure}[tbp]
\centering
\includegraphics[width=0.94\textwidth]{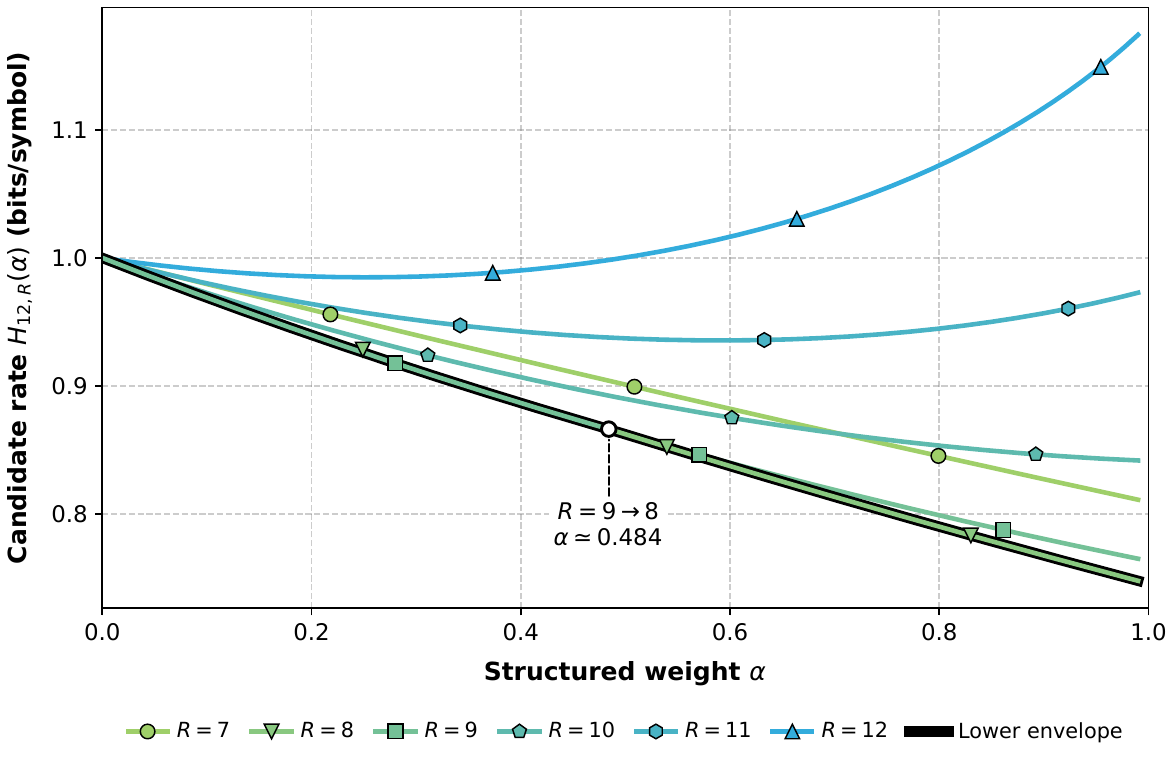}
\caption{Two-run rates $H_{12,R}(\alpha)$ for $R=7,\ldots,12$. The black outline traces the lower envelope.
The $R=7$ and $R=10$ curves cross near $\alpha=0.705$, where $R=8$ has lower cost than either.}
\label{fig:two_run_envelope}
\end{figure}

Each candidate word gives an upper bound on $h_\infty$. Equality with the minimum holds through $p=5$ by
\eqref{eq:balanced_order_two} and Propositions~\ref{prop:negative_three_four} and~\ref{prop:negative_five}.
Section~\ref{subsec:summary_audit} reports numerical checks at three weights through $p=24$. At $p=12$ the
minimizing run length changes from $R=9$ to $R=8$ near $\alpha=0.484$ (Figure~\ref{fig:two_run_envelope}).

\subsection{Limit of \texorpdfstring{$\min_R H_{p,R}(\alpha)$ as $p\to\infty$}%
    {the minimum over run lengths as p tends to infinity}}

The minimum over $R$ has a limit that can be computed independently of Conjecture~\ref{conj:two_run}. In the
scaling $R/p\to r$, the distinct counts in \eqref{eq:two_run_cost} give an integral and the repeated
count contributes an endpoint term.

\begin{proposition}[Limiting cost and optimal run ratio]
\label{prop:continuum_two_run}
Fix $0<\alpha<1$. For $x\in[0,1]$, define
\[
    f_\alpha(x)=-\log\left(\frac{1-\alpha}{2}+\alpha x\right).
\]
For a limiting run ratio $r\in[1/2,1]$, set
\begin{equation}
\label{eq:continuum_envelope}
    \mathcal H_\alpha(r)=\frac1r\left[
        \int_{1-r}^{r}f_\alpha(x)\,dx+(1-r)f_\alpha(r)
    \right].
\end{equation}
Then $\mathcal H_\alpha$ has a unique minimizer $r_*(\alpha)\in(1/2,1)$, which is locally real
analytic in $\alpha$. As $p\to\infty$,
\begin{equation}
\label{eq:continuum_limit}
    \min_{\lfloor p/2\rfloor+1\le R\le p}H_{p,R}(\alpha)
    =\mathcal H_\alpha(r_*(\alpha))+O_\alpha(p^{-1}),
\end{equation}
where the implicit constant may depend on $\alpha$, and every sequence of minimizing integer run lengths
$R_p$ satisfies $R_p/p\to r_*(\alpha)$.

With
\[
    z_\alpha(x)=\frac{1-\alpha}{2}+\alpha x,\qquad
    F_\alpha(x)=\frac{z_\alpha(x)[1-\ln z_\alpha(x)]}{\alpha\ln2},
\]
we have
\begin{equation}
\label{eq:continuum_closed_form}
    \mathcal H_\alpha(r)=
    \frac{F_\alpha(r)-F_\alpha(1-r)+(1-r)f_\alpha(r)}r.
\end{equation}
Moreover, $\min_r\mathcal H_\alpha(r)$ extends continuously to $\alpha=0$ with
value $1$, and as $\alpha\downarrow0$,
\begin{equation}
\label{eq:continuum_weak}
    \min_r\mathcal H_\alpha(r)
    =1-\frac{3-2\sqrt2}{\ln2}\alpha+O(\alpha^2),
    \qquad r_*(\alpha)\longrightarrow\frac1{\sqrt2}.
\end{equation}
At $r=1/\sqrt2$, the normalized mean satisfaction tends to $2-\sqrt2$ and the
complementary defect fraction to $\sqrt2-1$.
\end{proposition}

\begin{proof}
Write $r=R/p$ in \eqref{eq:two_run_cost} and divide numerator and denominator by $p$. The sum becomes
$\frac1p\sum_{m=p-R+1}^{R-1}f_\alpha(m/p)$, a Riemann sum for $\int_{1-r}^{r}f_\alpha(x)\,dx$, while the
repeated term contributes $(1-r+1/p)f_\alpha(r)$. Because $f_\alpha$ and $f_\alpha'$ are bounded on $[0,1]$,
\[
    H_{p,R}(\alpha)=\mathcal H_\alpha(R/p)+O_\alpha(p^{-1})
\]
uniformly over the allowed $R$. The grid $R/p$ has spacing $1/p$ and $\mathcal H_\alpha'$ is bounded on
$[1/2,1]$, so the two minima differ by $O_\alpha(p^{-1})$.
Equation~\eqref{eq:continuum_closed_form} follows from $F_\alpha'=f_\alpha$.

For uniqueness of the minimizer, set
\[
    A_\alpha(r)=\int_{1-r}^{r}f_\alpha(x)\,dx+(1-r)f_\alpha(r),
\]
whose derivatives are
\begin{align*}
    A_\alpha'(r)&=f_\alpha(1-r)+(1-r)f_\alpha'(r),\\
    A_\alpha''(r)&=-f_\alpha'(1-r)-f_\alpha'(r)
                      +(1-r)f_\alpha''(r)>0,
\end{align*}
since $f_\alpha'<0$ and $f_\alpha''>0$ on $[0,1]$. The derivative $\mathcal H_\alpha'(r)=N_\alpha(r)/r^2$ has
the sign of $N_\alpha(r)=rA_\alpha'(r)-A_\alpha(r)$. This numerator increases strictly because
$N_\alpha'(r)=rA_\alpha''(r)>0$. Its endpoint values satisfy
\[
    N_\alpha(1/2)=\tfrac14 f_\alpha'(1/2)<0,\qquad
    N_\alpha(1)=f_\alpha(0)-\int_0^1 f_\alpha(x)\,dx>0,
\]
so $N_\alpha$ has a unique simple zero $r_*(\alpha)\in(1/2,1)$. This zero minimizes $\mathcal H_\alpha$ and
depends analytically on $\alpha$ by the implicit function theorem. The uniform error bound implies that every
subsequential limit of $R_p/p$ minimizes $\mathcal H_\alpha$. Hence $R_p/p\to r_*(\alpha)$.

Substituting the uniform expansion $f_\alpha(x)=1-(2x-1)\alpha/\ln2+O(\alpha^2)$ into
\eqref{eq:continuum_envelope} gives
\[
    \mathcal H_\alpha(r)=
    1-\left(3-2r-\frac1r\right)\frac{\alpha}{\ln2}+O(\alpha^2)
\]
uniformly on $r\in[1/2,1]$. The factor $3-2r-1/r$ attains its unique maximum $3-2\sqrt2$ at $r=1/\sqrt2$,
which proves \eqref{eq:continuum_weak} and, by compactness, $r_*(\alpha)\to1/\sqrt2$. Evaluating
$\overline m_{p,R}/p\to2-r-1/(2r)$ at $r=1/\sqrt2$ gives the limiting satisfaction and defect fractions.
\end{proof}

\filbreak
\section{Min-entropy rates and verification}
\label{subsec:summary_audit}

In the two-lag rows of Table~\ref{tab:family_summary}, $a<b$ are the coprime lags after compression.

\begin{table}[!htbp]
\centering
\caption{Min-entropy rates for gbAR sources with uniform noise. The floor is $w_H=-\log(1-\beta/2)$, the costs
$w_a,w_b$ are defined in Section~\ref{subsec:two_lag}, and $c_m$ is given by
\eqref{eq:balanced_cost}. Only the last row is conjectural.}
\label{tab:family_summary}
\small
\renewcommand{\arraystretch}{1.2}
\begin{tabular*}{\linewidth}{@{\extracolsep{\fill}}lll@{}}
\toprule
Family & Condition & Rate $h_\infty$\\
\midrule
Nonnegative coefficients & $\alpha_i\ge0$ for all $i$ & $w_H$\\
Single lag & either sign & $w_H$\\
Alternating signs \eqref{eq:alternating_sign_definition} & even $p$ & $w_H$\\
    & odd $p$ & balanced negative rate at order $p$\\
\midrule
Two lags & $as_b+bs_a\equiv0\pmod2$ & $w_H$\\
    & $as_b+bs_a\equiv1\pmod2$ &
$w_H+\min\bigl\{\frac{w_a-w_H}{a},\frac{w_b-w_H}{b}\bigr\}$\\
\midrule
Balanced negative & $p=2$ & $(1+w_H)/2$\\
$\alpha_i=-\alpha/p$ & $p=3$ & $c_2$\\
    & $p=4$ & $(1+2c_3)/3$\\
    & $p=5$ & $(c_2+c_3+2c_4)/4$\\
    & $p\ge6$ & $\min_R H_{p,R}(\alpha)$ (conjecture)\\
\bottomrule
\end{tabular*}
\end{table}

\subsection{Numerical checks}

The code and Lean proofs are available on
GitHub.\footnote{\url{https://github.com/perlab-uc3m/binary-context-min-entropy/tree/v1.0.1}} The script
\path{checks/verify.py} tests the gbAR floor criterion for every nonempty signed lag set through order five,
with equal weights summing to $0.7$. It also checks \eqref{eq:p4_integer_certificate} on all $32$ edges at
order four and \eqref{eq:p5_integer_certificates} on all $64$ edges at order five.

For two lags, \path{checks/verify_two_lag_master.py} compares \eqref{eq:two_lag_master} with Karp's algorithm
for $16$ lag pairs, two frustrated sign patterns per pair, and $12$ weight pairs. All $384$ rates agree within
$10^{-9}$ bits per symbol. The script also checks \eqref{eq:frustration_inequality} on all $32{,}766$ binary
words of lengths $1$ through $14$ for each of $12$ choices of lags and signs. All $393{,}192$ tests pass, and
for each choice at least one word attains equality.

At $\alpha\in\{0.2,0.5,0.8\}$, Karp's algorithm on the full graph agrees with the two-run envelope within
$2\cdot10^{-10}$ bits per symbol for $2\le p\le13$. For $2\le p\le24$ at the same weights,
\path{checks/two_run_certificate.c} sets $\lambda$ to the envelope value and computes a potential by
successive relaxation. In double precision, every adjusted edge cost exceeds $\lambda-10^{-9}$. A rigorous
certificate would also require a bound on the rounding error.

\subsection{Lean~4 formalization}
\label{sec:lean}

In Lean~4 with Mathlib, we proved the block inequalities, the SIMTP identities, the cycle formula, and the
potential bounds under the assumptions of positive transition probabilities and a context law of full support.
The proof of Theorem~\ref{thm:cycle_formula} in the text also covers graphs with missing edges.

For parity rules, the formalization covers the equivalence of conditions 2 and 3 in
Theorem~\ref{thm:parity_floor} and the covering inequality \eqref{eq:syzygy_bound}. For gbAR it includes the
floor criterion and solution count, the action of masks on the transition kernel, the exact rate for two
coprime lags, and the balanced negative rates at orders three through five.

The proofs of the general parity count, stationarity, lag compression, the weighted bound, the profile and
continuum results, and Appendix~\ref{app:corrections} appear only in the text. The file \path{lean/MAP.md}
links each formalized result to its Lean declaration. The audit
\path{lean/AxiomAudit.lean} lists the axioms each proof uses.

\section{Conclusion}
\label{sec:conclusion}

Divide each rule polynomial by the common gcd and evaluate the quotients at $1$. The resulting vector and the
zero vector are the only compatible targets. For two incompatible lag rules, we can preserve either rule and
violate the other once per window. The smaller of the two mean costs gives the exact rate.

For equal negative coefficients, the pairwise inequalities already underestimate the minimum mean defect count
at order three. At order five, the exact mean still leaves a gap. A bound on the expected excess above three
disagreements closes it. For $p\ge6$ it remains open whether any periodic word has lower logarithmic cost
than the best word with two equal runs.

\section*{Acknowledgments}

This work received financial support from the Spanish Government through grant PID2023-148716OB-C33, funded by
MICIU/AEI/10.13039/501100011033, under the project ``DIstributed Smart Communications with Verifiable
EneRgy-optimal Yields (DISCOVERY)''. Additional support was provided by the Community of Madrid through the
research and development activities program, reference TEC-2024/COM-504 (RAMONES-CM), awarded via
Order~5696/2024 of the General Directorate of Research and Technological Innovation.

\section*{Declaration of generative AI and AI-assisted technologies in the manuscript preparation process}

The authors used Codex, Claude Code, Antigravity, and Astra for literature searches, mathematical derivations,
Lean proofs, numerical checks, and manuscript preparation, and Gemini for editing. The authors reviewed and
edited the output and take full responsibility for the manuscript.

\appendix
\section{R\'enyi entropy rates and finite-block corrections}
\label{app:corrections}

\subsection{Large-order expansion of the R\'enyi entropy rate}
\label{subsec:renyi_finite}

Throughout this appendix the context chain on $\mathcal S_p$ is irreducible. Write $p_z=P(Z=z)$. For
$0<q<\infty$, $q\ne1$, the R\'enyi entropy and its rate are
\[
    H_q(Z)=\frac{1}{1-q}\log\sum_z p_z^q,
    \qquad h_q=\lim_{n\to\infty}\frac{H_q(X_1^n)}n.
\]
The continuous extensions at $1$ and $\infty$ give the Shannon entropy $H_1(Z)=-\sum_{z:p_z>0}p_z\log p_z$ and
the min-entropy $H_\infty(Z)=-\log\max_z p_z$. The corresponding limits of $h_q$ are $h_1$ and $h_\infty$. For
$0<q<\infty$, $q\ne1$, the standard spectral formula~\cite{rached2001renyi} gives
\begin{equation}
\label{eq:renyi_spectral}
    h_q=\frac{1}{1-q}\log\lambda_q,
\end{equation}
where $\lambda_q$ is the Perron root (spectral radius) of the nonnegative transfer matrix $M_q$ with entries
\[
    (M_q)_{u,T(u,x)}=P(x\mid u)^q=2^{-q c(u,x)}
\]
on allowed edges and zero elsewhere. For $n\ge p$, conditioning on the first $p$ bits
expresses the $q$th-power block sum as
\[
    \sum_{u\in\mathcal S_p}\pi(u)^q
       \bigl(M_q^{n-p}\mathbf1\bigr)_u .
\]
Bounding $\mathbf1$ above and below by positive multiples of a positive Perron eigenvector gives
\eqref{eq:renyi_spectral}, even for periodic chains.

Fix an optimal potential $\varphi$ satisfying \eqref{eq:dual_certificate} with $\lambda=\mu^*$, and define the
reduced cost of an edge $e:u\to v$, writing $c(e)=c(u,x)$, by
\[
    r(e)=c(e)+\varphi(u)-\varphi(v)-\mu^*\ge0.
\]
An edge is \emph{tight} if $r(e)=0$. Let $K$ be the adjacency matrix of the tight edges, with $K_{u,v}=1$ for
a tight edge from $u$ to $v$ and $0$ otherwise. The \emph{critical graph} consists of the vertices and edges
on minimum mean cycles. Since reduced costs are nonnegative, a cycle has mean $\mu^*$
exactly when all its edges are tight.

The critical graph is therefore the union of the strongly connected components of the tight-edge graph that
contain a directed cycle, including single vertices with a self-loop. A topological ordering of the components
makes $K$ block triangular, so removing edges between components preserves $\rho(K)$. This spectral radius
determines the first correction to $h_\infty$.

\begin{proposition}[First-order correction to the min-entropy rate as $q\to\infty$]
\label{prop:large_order_renyi}
For every $q>1$,
\begin{equation}
\label{eq:renyi_bound}
    0\le h_q-h_\infty\le\frac{h_\infty}{q-1}\le\frac{1}{q-1}.
\end{equation}
More precisely, as $q\to\infty$,
\begin{equation}
\label{eq:renyi_correction}
    \lambda_q=2^{-q h_\infty}\bigl(\rho(K)+o(1)\bigr),
    \qquad
    h_q=h_\infty+
    \frac{h_\infty-\log\rho(K)}{q-1}
    +o(q^{-1}).
\end{equation}
\end{proposition}

\begin{proof}
Let $p_{\max}$ be the largest probability of a length-$n$ block. For $q>1$,
\[
    p_{\max}^q \le \sum_{x_1^n}P(X_1^n=x_1^n)^q
    \le p_{\max}^{q-1}.
\]
Take logarithms, divide by $n(1-q)<0$, and let $n\to\infty$ to get $h_\infty\le h_q\le qh_\infty/(q-1)$.
Because a binary block has at most $2^n$ outcomes, $h_\infty\le1$.

For \eqref{eq:renyi_correction}, let $D_q=\operatorname{diag}(2^{-q\varphi(u)})$. On each allowed edge
$e:u\to v$, diagonal similarity gives
\[
    \bigl(2^{q h_\infty}D_q M_q D_q^{-1}\bigr)_{u,v}
    =2^{-qr(e)},
\]
with zeros elsewhere. As $q\to\infty$, these entries tend to $1$ on tight edges and to $0$ on all others, so
$2^{q h_\infty}D_qM_qD_q^{-1}\to K$. Since the spectral radius is continuous in finite dimension,
$2^{q h_\infty}\lambda_q\to\rho(K)$, where $\rho(K)\ge1$ because $K$ contains a cycle. Taking
logarithms gives \eqref{eq:renyi_correction}.
\end{proof}

The number of length-$n$ paths in the critical graph grows at exponential rate $\log\rho(K)$. On each such
path, the cost is $nh_\infty$ plus the final potential minus the initial potential. For a single critical
cycle, $\rho(K)=1$ and $\log\rho(K)=0$. For a fair coin, every edge is critical, $h_\infty=1$, and
$\rho(K)=2$, so the leading correction vanishes.

On a fixed irreducible support, $\lambda_q$ is analytic in the positive transition probabilities for each
finite $q>0$. The branch crossings in $h_\infty$ arise in the limit $q\to\infty$.

\subsection{Periodicity of the finite-block corrections}
\label{subsec:periodicity}

For each strongly connected component of the critical graph, take the gcd of its directed cycle lengths. The
least common multiple of these gcds is the \emph{cyclicity} $\kappa$ of the critical graph. We use the
path-cost form of max-plus cyclicity~\cite{baccelli1992synchronization}.

For $u\in\mathcal S_p$ and $n\ge0$, let $D_u(n)$ be the minimum cost of a length-$n$ path
starting from $u$, with $D_u(0)=0$.

\begin{proposition}[Eventual periodicity of $D_u(n)-nh_\infty$]
\label{prop:block_periodicity}
There exists $N_0\ge0$ such that
\begin{equation}
\label{eq:continuation_periodicity}
    D_u(n+\kappa)=D_u(n)+\kappa h_\infty
\end{equation}
for every $u\in\mathcal S_p$ and every $n\ge N_0$. Consequently, after subtracting $n h_\infty$, the
worst-context, average-conditional, and stationary unconditional block min-entropies are eventually periodic
in $n$, with period dividing $\kappa$.
\end{proposition}

\begin{proof}
An optimal length-$n$ path from $u$ ending at $v$ has total reduced cost
$D_u(n)-n\mu^*+\varphi(u)-\varphi(v)$. From any $u$ we can reach a minimizing cycle in bounded time and then
follow it indefinitely. This bounds the reduced cost uniformly in $u$ and $n$. Since the graph is finite, only
a bounded number of edges on the path can have positive reduced cost.

A segment of tight edges changes strongly connected components at most $|\mathcal S_p|-1$ times. Thus the
longest tight segment within a single critical component tends to infinity
with $n$, uniformly over optimal paths.

In a strongly connected component of cyclicity $d$, all walks between two fixed vertices have the same length
modulo $d$. To see this, append the same return path to each walk. Conversely, every sufficiently large length
in this residue class occurs. The closed walks based at the first vertex have length gcd $d$, since a detour
to any cycle and back can include or omit that cycle.

Choose finitely many of these lengths with gcd $d$, divide them by $d$, and let $a$ be one of the resulting
integers. Modulo $a$, their nonnegative integer combinations form a subgroup of $\mathbb Z/a\mathbb Z$ by
finiteness. The divided lengths have gcd one, so this subgroup contains every residue. Adding copies of $a$
gives every sufficiently large integer. Prepending the corresponding closed walks to a
fixed connecting path proves the claim.

A common threshold works for all finitely many vertex pairs. Since $d$ divides $\kappa$ in every critical
component, we can lengthen a sufficiently long tight segment by $\kappa$ steps or shorten it by the same
amount, preserving the endpoints and the reduced cost. For large $n$, apply the first operation to an optimal
$n$-step path and the second to an optimal $(n+\kappa)$-step path. The path costs change by $\pm\kappa\mu^*$,
giving both inequalities in \eqref{eq:continuation_periodicity}.

The three unnormalized block min-entropies satisfy
\begin{align*}
    n h_\infty^{\mathrm{worst}}(n)&=\min_u D_u(n),\\
    n\widetilde h_\infty^{\mathrm{avg}}(n)
        &=-\log\sum_u\pi(u)2^{-D_u(n)},\\
    H_\infty(X_1^n)&=\min_u\{-\log\pi(u)+D_u(n-p)\},\qquad n\ge p,
\end{align*}
where the last line fixes the first $p$ bits and optimizes the remaining $n-p$ steps. The first two quantities
increase by $\kappa h_\infty$ when $n$ advances by $\kappa$ for $n\ge N_0$, and
the third does so for $n\ge N_0+p$.
\end{proof}

\subsection{R\'enyi rates for a single lag and for negative gbAR(2) sources}
\label{app:examples}

With a single active lag and uniform noise, every context has transition probabilities $1-\beta/2$ and
$\beta/2$ in some order. Each row of $M_q$ therefore sums to $(1-\beta/2)^q+(\beta/2)^q$, which is its Perron
root regardless of the lag or sign. By \eqref{eq:renyi_spectral},
\begin{equation}
\label{eq:gbar1_renyi}
    h_q=\frac{1}{1-q}\log\left[
        \left(1-\frac{\beta}{2}\right)^q
        +\left(\frac{\beta}{2}\right)^q
    \right].
\end{equation}
As $q$ increases from $1$ to $\infty$, $h_q$ decreases from the binary Shannon entropy $H_b(\beta/2)$ to the
noise floor $-\log(1-\beta/2)$, where $H_b(z)=-z\log z-(1-z)\log(1-z)$.

Now take two negative coefficients at lags $(a,b)=(1,2)$, with costs $w_\emptyset,w_1,w_2,w_{12}$ as in
Section~\ref{subsec:two_lag}. Bitwise complementation swaps $00\leftrightarrow11$ and $01\leftrightarrow10$
without changing any edge cost. Since the normalized Perron eigenvector of $M_q$ is unique, it respects this
symmetry and $M_q$ reduces to the $2\times2$ quotient matrix on the orbits $\{00,11\}$ and $\{01,10\}$,
\[
    \widetilde M_q=
    \begin{pmatrix}
        2^{-qw_\emptyset} & 2^{-qw_{12}}\\
        2^{-qw_2} & 2^{-qw_1}
    \end{pmatrix}.
\]
For $q>0$, $q\ne1$, its Perron root and R\'enyi rate are
\begin{align}
    \lambda_q
    &=\frac12\Bigl(
        2^{-qw_\emptyset}+2^{-qw_1}
        +\sqrt{(2^{-qw_\emptyset}-2^{-qw_1})^2
               +4\,2^{-q(w_{12}+w_2)}}
      \Bigr),
      \label{eq:order_two_renyi_root}\\
    h_q&=\frac{\log\lambda_q}{1-q}.
\end{align}
In the limit $q\to\infty$, the diagonal term $2^{-qw_1}$ produces the alternating branch $w_1$, while the
off-diagonal product $2^{-q(w_{12}+w_2)}$ produces the period-four branch
$(w_{12}+w_2)/2$ of \eqref{eq:negative_order_two}.

On the phase boundary $2w_1=w_{12}+w_2$, all six non-loop edges are critical. With contexts ordered
$00,01,10,11$, the tight-edge adjacency matrix is
\[
    K=\begin{pmatrix}
    0&1&0&0\\
    0&0&1&1\\
    1&1&0&0\\
    0&0&1&0
    \end{pmatrix}.
\]
Its quotient on $\{00,11\}$ and $\{01,10\}$ is $\left(\begin{smallmatrix}0&1\\1&1\end{smallmatrix}\right)$,
whose positive eigenvector lifts to one of $K$. We therefore have $\rho(K)=\tau=(1+\sqrt5)/2$, and
Proposition~\ref{prop:large_order_renyi} gives
\begin{equation}
\label{eq:golden_correction}
    h_q=h_\infty+
       \frac{h_\infty-\log\tau}{q-1}+o(q^{-1}).
\end{equation}
Away from the boundary the critical graph is a single cycle and $\rho(K)=1$. On the boundary the number of
critical paths of length $n$ grows as $\Theta(\tau^n)$. The critical graph is then strongly connected and
contains cycles $01\to10\to01$ and $00\to01\to10\to00$ of lengths two and three. The latter violates each lag
rule once per period, so an optimal word at the tie need not preserve either rule throughout.

The two cycle lengths are coprime, giving $\kappa=1$. By Proposition~\ref{prop:block_periodicity}, all three
corrections $H_*(n)-nh_\infty$ are eventually constant on the boundary. The critical cyclicities in
the two open regions are $2$ and $4$.

\printbibliography

@article{blanco2025machine,
  title={Machine learning predictors for min-entropy estimation},
  author={Blanco-Romero, Javier and Lorenzo, Vicente and Almenares Mendoza, Florina and D{\'i}az-S{\'a}nchez, Daniel},
  journal={Entropy},
  volume={27},
  number={2},
  eid={156},
  doi={10.3390/e27020156},
  year={2025},
  publisher={MDPI}
}

@article{jentsch2019generalized,
  title={Generalized binary time series models},
  author={Jentsch, Carsten and Reichmann, Lena},
  journal={Econometrics},
  volume={7},
  number={4},
  eid={47},
  doi={10.3390/econometrics7040047},
  year={2019},
  publisher={MDPI}
}

@article{karp1978characterization,
  title={A characterization of the minimum cycle mean in a digraph},
  author={Karp, Richard M},
  journal={Discrete Mathematics},
  volume={23},
  number={3},
  pages={309--311},
  year={1978},
  publisher={Elsevier}
}

@inproceedings{renyi1961measures,
  title={On measures of entropy and information},
  author={R{\'e}nyi, Alfr{\'e}d},
  booktitle={Proceedings of the Fourth Berkeley Symposium on Mathematical Statistics and Probability},
  volume={1},
  pages={547--562},
  year={1961},
  organization={University of California Press}
}

@article{jacobs1978discrete,
  title={Discrete time series generated by mixtures. {I}: Correlational and runs properties},
  author={Jacobs, Patricia A and Lewis, Peter A. W.},
  journal={Journal of the Royal Statistical Society. Series B (Methodological)},
  volume={40},
  number={1},
  pages={94--105},
  year={1978},
  publisher={Oxford University Press}
}

@article{santha1986generating,
  title={Generating quasi-random sequences from semi-random sources},
  author={Santha, Miklos and Vazirani, Umesh V},
  journal={Journal of Computer and System Sciences},
  volume={33},
  number={1},
  pages={75--87},
  year={1986},
  publisher={Elsevier}
}

@inproceedings{kelsey2015predictive,
  title={Predictive models for min-entropy estimation},
  author={Kelsey, John and McKay, Kerry A and S{\"o}nmez Turan, Meltem},
  booktitle={International Workshop on Cryptographic Hardware and Embedded Systems},
  pages={373--392},
  year={2015},
  organization={Springer}
}

@book{baccelli1992synchronization,
  title={Synchronization and Linearity: An Algebra for Discrete Event Systems},
  author={Baccelli, Fran{\c{c}}ois and Cohen, Guy and Olsder, Geert Jan and Quadrat, Jean-Pierre},
  year={1992},
  publisher={Wiley}
}

@article{rached2001renyi,
  author  = {Rached, Ziad and Alajaji, Fady and Campbell, L. Lorne},
  title   = {R{\'e}nyi's divergence and entropy rates for finite alphabet
             {M}arkov sources},
  journal = {IEEE Transactions on Information Theory},
  volume  = {47},
  number  = {4},
  pages   = {1553--1561},
  year    = {2001}
}

@article{poljak1992max,
  title={Max-cut in circulant graphs},
  author={Poljak, Svatopluk and Turz{\'i}k, Daniel},
  journal={Discrete Mathematics},
  volume={108},
  number={1-3},
  pages={379--392},
  year={1992},
  publisher={Elsevier}
}

@book{shaked2007stochastic,
  title={Stochastic orders},
  author={Shaked, Moshe and Shanthikumar, J George},
  year={2007},
  publisher={Springer}
}

@inproceedings{kamath2016estimation,
  author={Kamath, Sudeep and Verd{\'u}, Sergio},
  title={Estimation of entropy rate and {R{\'e}nyi} entropy rate for {Markov} chains},
  booktitle={2016 IEEE International Symposium on Information Theory (ISIT)},
  year={2016},
  pages={685--689},
  doi={10.1109/ISIT.2016.7541386}
}

@article{debski2017sequences,
  author={D{\k{e}}bski, Micha{\l} and Lonc, Zbigniew and Rz{\k{a}}{\.z}ewski, Pawe{\l}},
  title={Sequences of radius {$k$} for complete bipartite graphs},
  journal={Discrete Applied Mathematics},
  volume={225},
  pages={51--63},
  year={2017},
  eprinttype={arxiv},
  eprint={1711.05091}
}

@article{dodis2008fuzzy,
  author={Dodis, Yevgeniy and Ostrovsky, Rafail and Reyzin, Leonid and Smith, Adam},
  title={Fuzzy Extractors: How to Generate Strong Keys from Biometrics and Other Noisy Data},
  journal={SIAM Journal on Computing},
  volume={38},
  number={1},
  pages={97--139},
  year={2008},
  doi={10.1137/060651380}
}
\end{document}